\documentclass[10pt,journal]{IEEEtran}

\usepackage{amsmath,amssymb,amsthm}
\usepackage{bm}
\usepackage{times}
\usepackage{indentfirst}
\usepackage{enumitem}
\usepackage{cite}
\usepackage{xcolor}
\usepackage{array}
\usepackage{graphicx}
\usepackage[caption=false,font=footnotesize]{subfig}
\usepackage{booktabs}
\usepackage{placeins}
\usepackage{tikz}
\usetikzlibrary{arrows.meta}

\newtheorem{remark}{Remark}
\newtheorem{lemma}{Lemma}
\newtheorem{corollary}{Corollary}
\theoremstyle{definition}
\newtheorem{theorem}{Theorem}
\theoremstyle{plain}

\begin{document}

\title{Maximum-Ratio Transmission With Dynamic Metasurface-Enabled Generalized Pinching Antennas: Achievability and Array Gain Limits}
\author{Shan Shan and Chongjun Ouyang
\thanks{Shan Shan is with the School of Electrical and Electronic Engineering, Nanyang Technological University, Singapore 639798 (e-mail: {shan.shan}@ntu.edu.sg). Chongjun Ouyang is with the School of Electronic Engineering and Computer Science, Queen Mary University of London, London E1 4NS, U.K. (email: c.ouyang@qmul.ac.uk).}
}
\IEEEaftertitletext{\vspace{-3em}}
\maketitle

\begin{abstract}
Large-scale spatial reconfiguration is enabled through antenna placement in the pinching-antenna system (PASS). However, the phase alignment and power allocation required for maximum-ratio transmission (MRT) cannot generally be jointly realized through placement and binary activation alone. Additional control over the radiation coefficients is provided by dynamic metasurface-enabled generalized pinching antennas (DM-GPA), although the amplitude and phase of each coefficient are coupled by a Lorentzian constraint. In this paper, MRT achievability and array-gain limits are characterized for a single-waveguide DM-GPA system at a fixed total radiated power.
1) For the two-element case, DM-GPA is shown to attain the MRT bound or approach it arbitrarily closely by jointly adjusting the two radiation coefficients. Furthermore, a closed-form condition on the element spacing is derived to guarantee that DM-GPA can realize MRT at any user location between the two elements.
2) For the multi-element case, a quadratic transform-based algorithm is developed to jointly optimize the radiation coefficients under both continuous and discrete control.
Specifically, the optimal array gain under continuous control is shown to be at least half the MRT bound, thereby preserving the array gain scaling of MRT.
Under finite-resolution discrete control, the additional array gain loss due to $B$-bit quantization is bounded above by a term proportional to $4^{-B}$ whenever the continuous optimum is attained.
Numerical results are provided to demonstrate that (i) DM-GPA approaches the MRT bound more closely than conventional PASS across different deployment scenarios, (ii) DM-GPA maintains a substantially higher array-gain efficiency than conventional PASS as the array aperture increases, and (iii) 3-bit discrete control is sufficient for DM-GPA to achieve performance comparable to that attained under continuous control.
\end{abstract}


\section{Introduction}
\label{sec:introduction}
Multi-antenna transmission is a key technique for enhancing spectral efficiency and link reliability in wireless communication systems~\cite{lo1999maximum,chen2023energy}.
By adjusting the amplitudes and phases of the signals radiated by different antennas, the transmitter can achieve an array gain through coherent combining at the receiver.
For a given channel, maximum-ratio transmission (MRT) maximizes this gain by compensating for the channel phases and allocating the total transmit power in proportion to the individual channel power gains~\cite{lo1999maximum}.
In conventional fixed-antenna systems, the transmitter can optimize the antenna weights but has little control over the channel power gains that determine the MRT bound.
To further enhance the array gain, recent research has focused on flexible-antenna technologies that improve the individual channel power gains by actively reconfiguring the wireless channel~\cite{10910066,10945421,wang2026flexible}.
Reconfigurable intelligent surfaces (RISs) enhance the received power by adjusting the phases of reflected signals.
However, the gain provided by a passive RIS is limited by path loss over both the transmitter-to-RIS and RIS-to-user links.
Fluid antennas (FAs) and movable antennas (MAs) exploit spatial channel variations by adjusting antenna positions~\cite{chen2026channelmap,zhu2023movable}.
Despite this flexibility, their movement is typically limited to a few wavelengths, which restricts their ability to mitigate large-scale path loss~\cite{10945421}.

The pinching-antenna system (PASS) allows radiating locations to be reconfigured along a dielectric waveguide that spans the service region~\cite{10945421,liu2026architecture}.
This reconfiguration can be achieved through continuous placement of pinching antennas (PAs) along the waveguide or selective activation of PAs at preconfigured locations~\cite{fukuda2022pinching,wang2025modeling}.
The PAs couple the guided signal into free space at the selected locations~\cite{fukuda2022pinching}.
A PA close to the user can establish a strong line-of-sight (LoS) link with reduced free-space path loss~\cite{10945421}.
Multiple PAs can also provide an array gain when their locations are chosen so that the radiated signals combine coherently at the user~\cite{ouyang2025array}.

Existing studies have characterized the effects of PA placement and activation on the array gain.
The authors in~\cite{ouyang2025array} derived an upper bound and examined the effects of the number and spacing of PAs, while a closed-form gain expression for a PA cluster moved as a whole was obtained in~\cite{hou2026array}.
The analysis in~\cite{cheng2026trihybrid} further showed that activating additional PAs does not necessarily improve the received signal-to-noise ratio (SNR).
In the conventional PASS model considered here, the activated PAs share a common feed and radiate equal power.
Although PA placement can facilitate phase alignment at the receiver, the relative radiated amplitudes cannot be independently adjusted at the selected locations.
Coherent combining alone therefore does not generally achieve MRT, which also requires the radiated power to be allocated in proportion to the channel power gains.
An additional weak PA may even reduce the received SNR if its contribution cannot compensate for the power reduction at the other activated PAs~\cite{cheng2026trihybrid}.
These limitations motivate additional control over the radiation coefficients at PA locations that provide favorable channels~\cite{wang2026multiport}.

Additional control over the radiation coefficients has been investigated in reconfigurable PASS~\cite{wang2026multiport} and other generalized pinching-antenna (GPA) architectures~\cite{xu2026gpa}.
In radio-stripe GPA (RS-GPA), an active antenna processing unit (APU) is deployed at each radiation point~\cite{xu2026radiostripe}.
The complex transmit weights can be independently adjusted to realize MRT under a total-power constraint, at the cost of additional active circuitry and circuit power consumption.
Leaky-coaxial-cable GPA (LCX-GPA) provides another form of control through adjustable slot apertures~\cite{wang2026lcx,wang2026apertures}.
Under the model in~\cite{wang2026apertures}, 
MRT can be achieved when the slot channels have a common phase and the nonnegative real aperture coefficients are proportional to the channel magnitudes. However, these coefficients cannot compensate for arbitrary channel phase differences. A key question is therefore whether both the phase alignment and power allocation required by MRT can be achieved through element-level radiation control with a common RF feed.
\subsection{Motivation and Contributions}
In the dynamic metasurface-enabled GPA (DM-GPA) architecture proposed in~\cite{shan2026dmgpa}, radiating locations are electronically reconfigured through selective activation of pre-installed elements along a waveguide.
The radiation coefficient of each activated element can be individually adjusted, which provides additional control over the radiated amplitude and phase at the selected location~\cite{shan2026dmgpa,smith2017waveguide,shlezinger2021extreme}.
All activated elements share a common RF feed, and no dedicated APU is required at each radiation point.
However, the amplitude and phase of each coefficient remain coupled by a Lorentzian constraint~\cite{kimaryo2023downlink,zhang2022focusing}.
The phase shifts required for coherent combining therefore also constrain the radiated amplitudes.
Consequently, a coefficient design that aligns the received phases may not provide the power allocation required by MRT.

This coupling raises two questions.
\emph{Under what conditions can DM-GPA realize MRT? When exact attainment is impossible, can the MRT bound be approached arbitrarily closely, or does an irreducible array-gain loss remain?}
To address these questions, we characterize the array-gain limits at a fixed total radiated power and develop radiation-coefficient designs under continuous and finite-resolution control.
The main contributions are summarized as follows.
\begin{itemize}
  \item We consider a DM-GPA system in which a base station serves a single-antenna user via a single waveguide for downlink transmission. For a given total radiated power, we express the array gain as a function of the radiation coefficients and quantify the gain loss with respect to (w.r.t.)~MRT. The model accommodates both continuous and $B$-bit discrete control, with $B=1$ corresponding to binary activation in conventional PASS.
  \item For the two-element case, we characterize the optimal array gain of DM-GPA under continuous control in closed form. Our analysis reveals that (i) for equal channel amplitudes, adjusting the radiation coefficient of one element while keeping the other at resonance can improve the array gain over conventional PASS by up to $70.7\%$, and (ii) jointly adjusting both radiation coefficients enables DM-GPA to attain the MRT bound or approach it arbitrarily closely even for unequal channel amplitudes. (iii) For element spacings that are integer multiples of the guided wavelength, we further derive the critical spacing below which DM-GPA can realize MRT at any user location between the two elements.
  \item For the multi-element case, we develop a quadratic transform-based algorithm to jointly optimize the radiation coefficients under both continuous and discrete control. Specifically, the joint design reduces to a search over a single complex variable irrespective of the number of elements. We further establish a geometric criterion for realizing MRT under continuous control. 
  Our analysis shows that (i) the Lorentzian constraint may impose a fundamental limit on the achievable array gain of DM-GPA, which prevents it from approaching the MRT bound arbitrarily closely, (ii) the optimal array gain under continuous control is nevertheless at least half the MRT bound, thereby preserving the array gain scaling of MRT, 
  and (iii) the additional array gain loss due to $B$-bit quantization is bounded above by a term proportional to $4^{-B}$ whenever the continuous optimum is attained.
  \item We present numerical results to validate the theoretical analysis and demonstrate that DM-GPA approaches the MRT bound more closely than conventional PASS. In particular, (i) DM-GPA maintains a substantially higher array-gain efficiency than conventional PASS as the array aperture increases, (ii) increasing the maximum number of activated elements further improves the average achievable rate of DM-GPA even after that of conventional PASS saturates, and (iii) 3-bit discrete control achieves nearly the same average rate as continuous control in the considered deployments.
\end{itemize}

\subsection{Organization and Notations}
The remainder of this paper is organized as follows. Section~\ref{sec:system_model} introduces the DM-GPA system model and defines the performance metrics and benchmarks for the array gain analysis. Section~\ref{sec:two_element} analyzes the array gain for the two-element case and investigates the impact of element spacing. In Section~\ref{sec:multi_element}, we extend the analysis to multiple elements and jointly optimize their radiation coefficients under continuous and finite-resolution control. Numerical results are presented in Section~\ref{sec:numerical_results}. Finally, Section~\ref{sec:conclusion} concludes this paper.

\emph{Notations}: Scalars, vectors, and matrices are represented by regular, bold lowercase, and bold uppercase letters (e.g., $x$, $\mathbf x$, and $\mathbf X$), respectively. The sets of complex numbers, integers, and positive integers are denoted by $\mathbb C$, $\mathbb Z$, and $\mathbb Z_{+}$, respectively. The conjugate, transpose, and conjugate transpose operators are denoted by $(\cdot)^*$, $(\cdot)^{\rm T}$, and $(\cdot)^{\rm H}$, respectively. The magnitude, phase, real part, and imaginary part of a complex number are denoted by $|\cdot|$, $\arg(\cdot)$, $\operatorname{Re}\{\cdot\}$, and $\operatorname{Im}\{\cdot\}$, respectively. The imaginary unit is denoted by $\mathrm{j}$. For a vector $\mathbf x$, $\|\mathbf x\|_0$ denotes the number of nonzero entries. The expectation operator is denoted by $\mathbb E[\cdot]$. $\mathcal{CN}(0,\sigma^2)$ denotes a circularly symmetric complex Gaussian distribution with zero mean and variance $\sigma^2$. The big-O notation is denoted by $\mathcal{O}(\cdot)$.

\section{System Model}
\label{sec:system_model}
Consider a single-user downlink scenario, where a base station (BS) serves a single-antenna user via a DM-GPA system, as illustrated in Fig.~\ref{fig:system_model}. Assume that $N$ electronically tunable meta-atoms are pre-installed along a single waveguide to serve as radiating elements. The BS reconfigures the effective channel to the user by selectively activating these elements and adjusting their radiation coefficients.

\subsection{Radiation and Channel Models}
\begin{figure}[!t]
\centering
\begin{tikzpicture}[scale=0.84,>=Stealth,font=\footnotesize]
\node at (6.8,3.55) {Waveguide};
\fill[blue!8] (0,3.0) rectangle (7.6,3.3);
\draw[thick] (0,3.0) rectangle (7.6,3.3);
\draw[->,thick] (-0.8,3.15) -- (0,3.15) node[pos=0,left] {feed};
\draw[<->] (0.6,3.5) -- (1.4,3.5) node[midway,above] {$\Delta$};
\draw[gray] (0.6,3.3) -- (0.6,3.58); \draw[gray] (1.4,3.3) -- (1.4,3.58);
\foreach \x/\c in {0.6/orange,1.4/orange,2.2/white,3.0/orange!45,3.8/orange,4.6/orange!45,5.4/white,6.2/orange,7.0/orange!45}{
  \draw[fill=\c] (\x-0.17,2.84) rectangle (\x+0.17,3.0);
}
\node[below] at (0.6,2.82) {$x_1$};
\node[below] at (1.4,2.82) {$x_2$};
\node[below] at (7.0,2.82) {$x_N$};
\fill (4.6,0.0) circle (2pt) node[below] {user};
\foreach \x in {0.6,1.4,3.0,3.8,4.6,6.2,7.0}{\draw[dashed,gray] (\x,2.84) -- (4.6,0.0);}
\node[gray] at (6.2,1.2) {$r_n$};
\draw[<->] (8.1,0.0) -- (8.1,3.0) node[midway,right] {$H$};
\draw (7.8,0) -- (8.4,0);
\begin{scope}[shift={(0.05,0.55)},scale=1.25]
\draw[->,gray] (-0.25,0) -- (1.35,0) node[below] {\scriptsize $\operatorname{Re}$};
\draw[->,gray] (0,-0.62) -- (0,0.68) node[above] {\scriptsize $\operatorname{Im}$};
\draw[thick] (0.5,0) circle (0.5);
\fill[white] (0,0) circle (1.8pt); \draw (0,0) circle (1.8pt);
\fill[orange] (1,0) circle (1.8pt); \draw (1,0) circle (1.8pt);
\fill[orange!45] (0.5,0.5) circle (1.8pt); \draw (0.5,0.5) circle (1.8pt);
\fill[orange!45] (0.854,-0.354) circle (1.8pt); \draw (0.854,-0.354) circle (1.8pt);
\node[left] at (-0.03,-0.17) {\scriptsize off};
\node[above right] at (0.97,0.02) {\scriptsize resonance};
\node at (0.5,-0.78) {\scriptsize $q=\cos\delta\,e^{\mathrm j\delta}$};
\end{scope}
\end{tikzpicture}
\caption{DM-GPA architecture with a single waveguide and Lorentzian response of a meta-atom.}
\label{fig:system_model}
\end{figure}
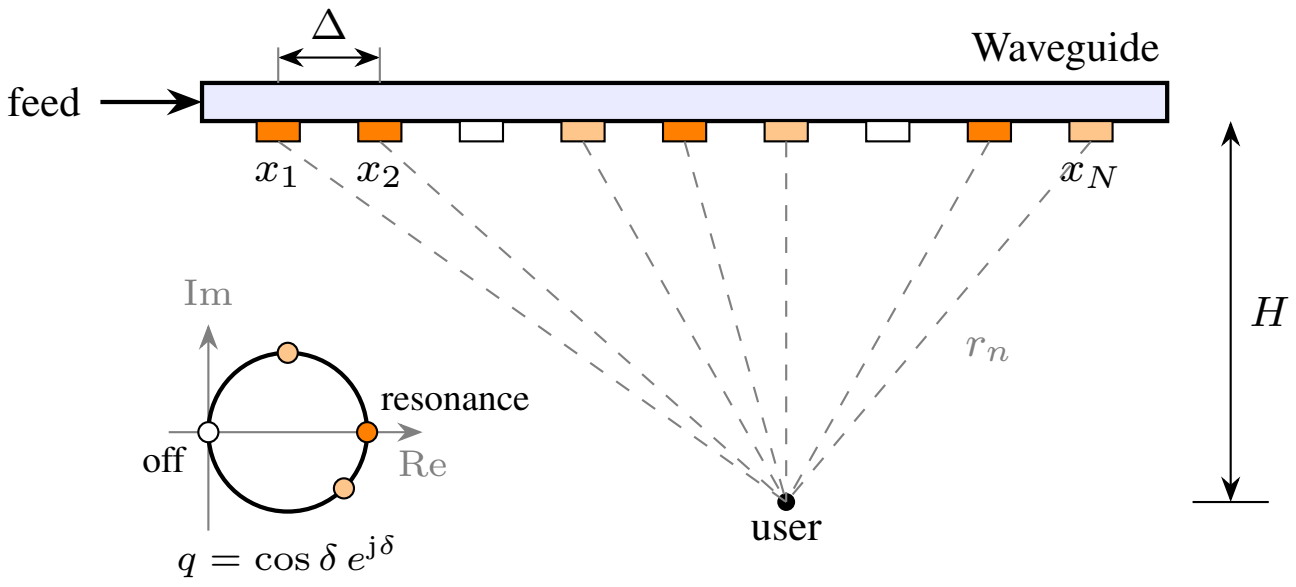

Denote the set of candidate activation locations along the waveguide by $\mathcal S_x=\{x_1,\ldots,x_N\}$. As illustrated in Fig.~\ref{fig:system_model}, the signal transmitted via the $n$th element travels a distance of $x_n$ along the waveguide and a distance of $r_n>0$ in free space, where $n\in\mathcal N\triangleq\{1,\ldots,N\}$.
Following~\cite{smith2017waveguide}, we neglect mutual coupling among the meta-atoms. To isolate the impact of the Lorentzian constraint on the array gain, we neglect the propagation attenuation along the waveguide. The cascaded channel coefficient from the feed point to the user via the $n$th element is given by\footnote{In DM-GPA, elements close to the user can be activated to establish strong LoS links~\cite{shan2026dmgpa}. We consider an unobstructed deployment in which the direct path dominates and thus retain only the LoS component of each free-space link.}
\begin{equation}
  g_n=\frac{\sqrt{\eta_0}}{r_n}
  \exp\big[-\mathrm{j}(k_0r_n+\beta_{\rm g}x_n)\big],
  \label{eq:channel}
\end{equation}
where $\eta_0$ denotes the reference channel power gain in free space. The free-space and guided wavenumbers are denoted by $k_0=2\pi/\lambda$ and $\beta_{\rm g}=2\pi/\lambda_{\rm g}$, respectively, where $\lambda$ and $\lambda_{\rm g}$ are the corresponding wavelengths. The channel coefficients $g_n$, $n\in\mathcal N$, are assumed to be known at the BS.

Let $q_n$ denote the radiation coefficient of the $n$th element. Its contribution to the received signal is proportional to $g_nq_n$. In DM-GPA, the amplitude and phase of $q_n$ are coupled by the Lorentzian constraint~\cite{kimaryo2023downlink,zhang2022focusing}. Taking the phase at resonance as the common reference, we can express $q_n$ as follows:
\begin{equation}
  q_n(\delta_n)=\cos\delta_n\exp(\mathrm{j}\delta_n),\qquad
  -\frac{\pi}{2}\leq\delta_n\leq\frac{\pi}{2},
  \label{eq:lorentzian}
\end{equation}
where $\delta_n$ denotes the tunable phase parameter of the $n$th element. As $|\delta_n|$ increases from $0$ to $\pi/2$, $|q_n|$ decreases from $1$ to $0$. In particular, restricting each element to either resonance ($q_n=1$) or deactivation ($q_n=0$) recovers the binary activation model of conventional PASS. In this case, the radiation coefficient of the $n$th PA is given by
\begin{equation}
  q_n=b_n,\qquad b_n\in\mathcal Q_{\rm P}\triangleq\{0,1\},
  \label{eq:binary_coefficient}
\end{equation}
where $b_n=1$ if the $n$th PA is activated and $b_n=0$ otherwise.

For DM-GPA with continuous control, $q_n$ can take any value on the Lorentzian circle shown in Fig.~\ref{fig:system_model}. In particular, since $q_n=[1+\exp(\mathrm{j}2\delta_n)]/2$, the feasible set of radiation coefficients is given by
\begin{subequations}
\label{eq:lorentzian_circle}
\begin{equation}
  \mathcal Q_{\rm L}=\{w\in\mathbb C:|w-1/2|=1/2\}.
  \label{eq:lorentzian_circle_set}
\end{equation}
It follows from~\eqref{eq:lorentzian_circle_set} that
\begin{equation}
  |w|^2=\operatorname{Re}\{w\},\qquad w\in\mathcal Q_{\rm L}.
  \label{eq:lorentzian_circle_identity}
\end{equation}
\end{subequations}

For $B$-bit control, assume that the $2^B$ feasible radiation coefficients are uniformly spaced along the Lorentzian circle. The corresponding feasible set is given by
\begin{equation}
  \mathcal Q_{B}=\left\{\frac{1+\exp(\mathrm{j}2\pi k/2^B)}{2}:
  k=0,\ldots,2^B-1\right\},
  \label{eq:quantized_coefficients}
\end{equation}
where $B$ is a positive integer. For $B=1$, the feasible set reduces to that of conventional PASS. Moreover, since the coefficient with index $k$ in $\mathcal Q_{B}$ has index $2k$ in $\mathcal Q_{B+1}$, we have $\mathcal Q_{\rm P}=\mathcal Q_1\subset\mathcal Q_2\subset\mathcal Q_3 \subset\cdots\subset\mathcal Q_{\rm L}$. Since $q_n=0$ deactivates the $n$th element, optimizing the radiation coefficients also determines the set of activated elements.

\subsection{Transmission Model and Performance Metrics}
Let $s$ and $\mathbf q=[q_1,\ldots,q_N]^{\rm T}$ denote the information symbol intended for the user and the radiation coefficient vector, respectively. Assume that $\mathbb E[|s|^2]=1$ and that at least one element is activated for transmission, i.e., $\mathbf q\neq\mathbf0$.

Since in-waveguide attenuation is neglected, the signal radiated by the $n$th element can be expressed as follows:
\begin{equation}
  s_n=\xi q_n\exp(-\mathrm{j}\beta_{\rm g}x_n)s,
  \label{eq:radiated_signal}
\end{equation}
where $\xi>0$ denotes the common amplitude scaling factor controlled by the BS through the waveguide feed. Accordingly, the power radiated by the $n$th element and the total radiated power are given by
\begin{align}
  P_n&=\mathbb E[|s_n|^2]=\xi^2|q_n|^2,
  \label{eq:element_power}\\
  P_{\rm t}&=\sum_{n=1}^N P_n=\xi^2\sum_{n=1}^N|q_n|^2.
  \label{eq:total_radiated_power}
\end{align}
Following the power normalization adopted in~\cite{boateng2025beamforming,carlson2026wideband}, we assume that the BS adjusts $\xi$ to maintain the same total radiated power $P_{\rm t}$ for all feasible $\mathbf q$. It follows from~\eqref{eq:element_power} and~\eqref{eq:total_radiated_power} that
\begin{align}
  \xi&=\frac{\sqrt{P_{\rm t}}}{\sqrt{\sum_{i=1}^N|q_i|^2}},
  \label{eq:amplitude_scaling}\\
  P_n&=P_{\rm t}\frac{|q_n|^2}{\sum_{i=1}^N|q_i|^2}.
  \label{eq:power_allocation}
\end{align}
Since $|q_n|^2=\cos^2\delta_n$ by~\eqref{eq:lorentzian}, adjusting the phase parameter of one element can change the power allocation among all activated elements.

With $g_n$ defined in~\eqref{eq:channel}, the signal received by the user can be expressed as follows:
\begin{equation}
  y=\xi\left(\sum_{n=1}^{N}g_nq_n\right)s+z
  =\sqrt{P_{\rm t}}\,h(\mathbf q)s+z,
  \label{eq:received_signal}
\end{equation}
where $z\sim\mathcal{CN}(0,\sigma^2)$ denotes the additive white Gaussian noise and $h(\mathbf q)$ denotes the effective channel from the BS to the user. Substituting~\eqref{eq:amplitude_scaling} into~\eqref{eq:received_signal} yields
\begin{equation}
  h(\mathbf q)=\frac{\sum_{n=1}^{N}g_nq_n}
  {\sqrt{\sum_{n=1}^{N}|q_n|^2}}.
  \label{eq:effective_channel}
\end{equation}

The array gain of DM-GPA is defined as follows:
\begin{equation}
  G(\mathbf q)\triangleq|h(\mathbf q)|^2
  =\frac{\left|\sum_{n=1}^{N}g_nq_n\right|^2}
  {\sum_{n=1}^{N}|q_n|^2}.
  \label{eq:general_gain}
\end{equation}
The corresponding received SNR and achievable rate are $P_{\rm t}G(\mathbf q)/\sigma^2$ and $\log_2(1+P_{\rm t}G(\mathbf q)/\sigma^2)$, respectively. Let $G_{\rm D}^{\star}$ denote the supremum of $G(\mathbf q)$ over all feasible nonzero vectors under continuous control. For $B$-bit control, the corresponding maximum is denoted by $G_B^{\star}$.

To quantify the gain over conventional PASS and the loss w.r.t.~MRT, we consider the following two benchmarks. For a fair comparison, the same candidate activation locations, propagation channels, and total radiated power are assumed for all schemes.

\subsubsection{Conventional PASS}
Let $\mathbf b=[b_1,\ldots,b_N]^{\rm T}\neq\mathbf0$ denote the PA activation vector. Since $q_n=b_n\in\{0,1\}$ for conventional PASS, it follows from~\eqref{eq:power_allocation} that each activated PA radiates the same power $P_{\rm t}/\sum_{i=1}^{N}b_i$. Substituting~\eqref{eq:binary_coefficient} into~\eqref{eq:general_gain} yields
\begin{equation}
  G_{\rm P}(\mathbf b)=
  \frac{\left|\sum_{n=1}^{N}b_ng_n\right|^2}{\sum_{n=1}^{N}b_n}.
  \label{eq:binary_gain}
\end{equation}
Denote the maximum of $G_{\rm P}(\mathbf b)$ over all nonzero binary activation vectors by $G_{\rm P}^{\star}$. For any given PA activation pattern, DM-GPA can achieve the same array gain by setting $\mathbf q=\mathbf b$.

\subsubsection{MRT Upper Bound}
Consider the case where the amplitude and phase of each radiation coefficient can be independently adjusted, as can be realized in RS-GPA~\cite{xu2026radiostripe}. By applying the Cauchy-Schwarz inequality to~\eqref{eq:general_gain}, we have
\begin{equation}
  G(\mathbf q)\leq G_{\rm ideal}\triangleq\sum_{n=1}^{N}|g_n|^2,
  \label{eq:ideal_bound}
\end{equation}
where equality holds if and only if there exists a nonzero complex scalar $\alpha$ such that $q_n=\alpha g_n^*$ for all $n\in\mathcal N$. In this case, the signals arrive in phase at the user, and each element radiates a fraction of the total power proportional to its channel power gain. These two properties realize MRT.

It follows from $\mathcal Q_{\rm P}=\mathcal Q_1\subseteq\mathcal Q_{B}\subset\mathcal Q_{\rm L}$ and~\eqref{eq:ideal_bound} that
\begin{equation}
  G_{\rm P}^{\star}=G_1^{\star}\leq G_B^{\star}
  \leq G_{\rm D}^{\star}\leq G_{\rm ideal}.
  \label{eq:performance_hierarchy}
\end{equation}
For a given channel realization, $1-G(\mathbf q)/G_{\rm ideal}$ quantifies the relative array gain loss of DM-GPA w.r.t.~MRT.

\section{Array Gain and MRT Achievability With Two Elements}
\label{sec:two_element}
We first consider the two-element case. To quantify the benefit of adjusting a single radiation coefficient, we compare the array gains of DM-GPA and conventional PASS with $q_1=1$ in both systems. We then investigate when DM-GPA can realize MRT by jointly adjusting both radiation coefficients.

\subsection{Maximum Array Gain at Fixed Element Locations}
When only the first element is activated, DM-GPA and conventional PASS achieve the same array gain $|g_1|^2$. We use this gain as the reference for both systems. For DM-GPA, let $\delta=\delta_2$ and $t(\delta)=q_2(\delta)=\cos\delta\exp(\mathrm{j}\delta)$ as in~\eqref{eq:lorentzian}. Substituting $q_1=1$ into~\eqref{eq:effective_channel} yields
\begin{subequations}
\label{eq:two_channels}
\begin{align}
  h_{\rm D}(\delta)&=\frac{g_1+t(\delta)g_2}{\sqrt{1+\cos^2\delta}},
  \label{eq:two_dm_gpa_channel}\\
  h_{\rm P}&=g_1,
  \label{eq:two_reference_channel}
\end{align}
\end{subequations}
where $h_{\rm D}(\delta)$ denotes the effective channel of DM-GPA and $h_{\rm P}$ denotes that of conventional PASS with only the first PA activated.

Let $\Delta=x_2-x_1$ denote the element spacing. According to~\eqref{eq:channel}, we have $g_2/g_1=\eta\exp(-\mathrm{j}\psi)$, where the channel amplitude ratio $\eta\geq0$ and phase difference $\psi$ are given by
\begin{subequations}
\label{eq:relative_channel_parameters}
\begin{align}
  \eta&=\frac{r_1}{r_2},
  \label{eq:physical_amplitude}\\
  \psi&=\beta_{\rm g}\Delta+k_0(r_2-r_1)\pmod{2\pi}.
  \label{eq:physical_phase}
\end{align}
\end{subequations}
Using~\eqref{eq:two_channels} and~\eqref{eq:relative_channel_parameters}, we express the normalized array gain of DM-GPA as follows:
\begin{equation}
  \Gamma(\delta)\!\triangleq\!\frac{|h_{\rm D}(\delta)|^2}{|h_{\rm P}|^2}
  \!=\!\frac{1+\eta^2\cos^2\delta+
  2\eta\cos\delta\cos(\delta-\psi)}{1+\cos^2\delta}.
  \label{eq:two_gain}
\end{equation}
When both elements are activated, the two signals arrive at the user with a phase difference of $\psi-\delta$. However, adjusting $\delta$ for phase alignment also changes the power allocation between the two elements, since $P_2/P_1=\cos^2\delta$ by~\eqref{eq:power_allocation}.

To determine the optimal radiation coefficient $q_2$, define
\begin{subequations}
\label{eq:two_parameters}
\begin{align}
  \mathbf u&=\begin{bmatrix}\cos\delta\\\sin\delta\end{bmatrix},
  \label{eq:two_direction}\\
  a&=1+\eta^2+2\eta\cos\psi,
  \label{eq:two_parameter_a}\\
  b&=\eta\sin\psi.
  \label{eq:two_parameter_b}
\end{align}
\end{subequations}
Expanding $\cos(\delta-\psi)$ and using $\cos^2\delta+\sin^2\delta=1$, we can rewrite~\eqref{eq:two_gain} as the generalized Rayleigh quotient
\begin{equation}
  \Gamma(\delta)=\frac{\mathbf u^{\rm T}\mathbf A\mathbf u}
  {\mathbf u^{\rm T}\mathbf B\mathbf u},
  \label{eq:two_quadratic_form}
\end{equation}
where
\begin{equation}
  \mathbf A=\begin{bmatrix}a&b\\b&1\end{bmatrix},\qquad
  \mathbf B=\begin{bmatrix}2&0\\0&1\end{bmatrix}.
  \label{eq:two_matrices}
\end{equation}
The following lemma gives the optimal $q_2$ and the resulting array gain in closed form.

\begin{lemma}
\label{lem:two_optimal}
For $q_1=1$ and $q_2\in\mathcal Q_{\rm L}$, the maximum normalized array gain of DM-GPA is given by
\begin{equation}
  \Gamma^\star(\eta,\psi)=
  \frac{a+2+\sqrt{(a-2)^2+8b^2}}{4}.
  \label{eq:two_optimal_gain}
\end{equation}
For $b\neq0$, the optimal radiation coefficient is $q_2^\star=\cos\delta^\star\exp(\mathrm{j}\delta^\star)$, where
\begin{equation}
  \tan\delta^\star=\frac{b}{\Gamma^\star-1},\qquad
  \delta^\star\in(-\pi/2,\pi/2).
  \label{eq:two_optimal_phase_parameter}
\end{equation}
For $b=0$, we have $q_2^\star=1$ if $a>2$ and $q_2^\star=0$ if $a<2$. If $b=0$ and $a=2$, any $q_2\in\mathcal Q_{\rm L}$ is optimal.
\end{lemma}
\begin{proof}
Since $\mathbf B$ is positive definite, the maximum of~\eqref{eq:two_quadratic_form} over all nonzero real vectors is the largest generalized eigenvalue of $(\mathbf A,\mathbf B)$. A corresponding unit eigenvector can always be chosen with a nonnegative first entry and hence expressed as in~\eqref{eq:two_direction} for some $\delta\in[-\pi/2,\pi/2]$. Expanding $\det(\mathbf A-\Gamma\mathbf B)=0$ yields
\begin{equation}
  2\Gamma^2-(a+2)\Gamma+a-b^2=0.
  \label{eq:two_characteristic}
\end{equation}
The larger root gives~\eqref{eq:two_optimal_gain}. For $b\neq0$, we have $\Gamma^\star>1$, and the second row of $\mathbf A\mathbf u=\Gamma^\star\mathbf B\mathbf u$ yields~\eqref{eq:two_optimal_phase_parameter}. For $b=0$, the generalized eigenvalues are $a/2$ and $1$, attained at $q_2=1$ and $q_2=0$, respectively. If they coincide, $\mathbf A=\mathbf B$ and $\Gamma(\delta)=1$ for all feasible $\delta$.
\end{proof}

Since DM-GPA can always achieve the single-element gain by setting $q_2=0$, we have
\begin{equation}
  \Gamma^\star(\eta,\psi)\geq1,
  \label{eq:two_containment}
\end{equation}
where equality holds if and only if $b=0$ and $a\leq2$. Thus, for $\eta>0$ and $\sin\psi\neq0$, optimizing $q_2$ strictly improves the array gain over single-element transmission.

To quantify this improvement, we consider two adjacent elements whose spacing is much smaller than their respective distances to the user, i.e., $\Delta\ll\min\{r_1,r_2\}$. In this case, the two channels have nearly equal amplitudes, while the phase difference $\psi$ in~\eqref{eq:physical_phase} can still be significant. Setting $\eta=1$ in~\eqref{eq:two_optimal_gain} yields
\begin{equation}
  F(\psi)\triangleq\Gamma^\star(1,\psi)
  =1+\frac{\cos\psi+\sqrt{1+\sin^2\psi}}{2}.
  \label{eq:phase_gain}
\end{equation}
\begin{remark}
\label{rem:two_phase_extremes}
For equal channel amplitudes, $F(\psi)$ is an even, $2\pi$-periodic function satisfying $1\leq F(\psi)\leq2$. In particular, $F(2m\pi)=2$ and $F((2m+1)\pi)=1$ for all $m\in\mathbb Z$. When the two channel coefficients are in phase, setting $q_2=1$ enables coherent combining with equal power allocation, which results in a $3$~dB array gain improvement over single-element case. When the two channel coefficients are in phase opposition, it is optimal to deactivate the second element.
\end{remark}

\subsection{Comparison With MRT and Conventional PASS}
As shown in Remark~\ref{rem:two_phase_extremes}, both DM-GPA and conventional PASS realize MRT by setting $q_2=1$ when $g_1=g_2$. We further investigate whether DM-GPA can also realize MRT for unequal channel amplitudes by adjusting $q_2$.

\begin{lemma}
\label{lem:two_mrt_loss}
For $q_1=1$ and $q_2=t(\delta)$, the normalized array gain loss of DM-GPA w.r.t.~MRT is
\begin{equation}
  1+\eta^2-\Gamma(\delta)
  =\frac{|t(\delta)-\eta\exp(\mathrm{j}\psi)|^2}{1+|t(\delta)|^2}.
  \label{eq:two_mrt_loss}
\end{equation}
\end{lemma}
\begin{proof}
It follows from~\eqref{eq:ideal_bound} that the normalized MRT bound is $1+\eta^2$. Subtracting~\eqref{eq:two_gain} from this bound and completing the square yields~\eqref{eq:two_mrt_loss}.
\end{proof}
According to Lemma~\ref{lem:two_mrt_loss}, the array gain loss vanishes if and only if $q_2=\eta\exp(\mathrm{j}\psi)$. Substituting this coefficient into the Lorentzian constraint in~\eqref{eq:lorentzian_circle_identity} yields $\eta^2=\eta\cos\psi$. For $\eta=0$, deactivating the second element realizes MRT.

\begin{remark}
\label{rem:two_mrt}
For $q_1=1$ and $\eta>0$, DM-GPA can realize MRT if and only if $\eta=\cos\psi$. In particular, when the second channel is weaker, i.e., $0<\eta<1$, DM-GPA attains the MRT bound at a nonzero phase difference of $\psi=\pm\arccos\eta$ modulo $2\pi$. At either phase difference, adjusting $\delta$ for coherent combining also reduces $|q_2|$ to $\eta$, yielding the power allocation $P_2/P_1=\eta^2$ required by MRT. For $\eta>1$, MRT requires $|q_2|>1$, which violates the Lorentzian constraint.
\end{remark}

For $\eta>0$, conventional PASS can realize MRT only when $g_1=g_2$, since $q_2\in\{0,1\}$. The normalized array gains for $q_2=0$ and $q_2=1$ are $1$ and $a/2$, respectively. Hence, the maximum normalized array gain of conventional PASS is
\begin{equation}
  \Gamma_{\rm P}^\star(\eta,\psi)
  =\max\left\{1,\frac{a}{2}\right\}
  =\frac{a+2+|a-2|}{4}.
  \label{eq:two_pass_optimal}
\end{equation}
To quantify the benefit of adjusting $q_2$, we subtract~\eqref{eq:two_pass_optimal} from~\eqref{eq:two_optimal_gain} and obtain
\begin{equation}
  \Gamma^\star-\Gamma_{\rm P}^\star
  =\frac{\sqrt{(a-2)^2+8b^2}-|a-2|}{4}
  \leq\frac{|b|}{\sqrt{2}}.
  \label{eq:two_pass_gain_difference}
\end{equation}
Thus, DM-GPA achieves a strictly higher array gain than conventional PASS if and only if $\eta\sin\psi\neq0$.

For equal channel amplitudes, $\Gamma_{\rm P}^\star=1+\max\{0,\cos\psi\}\geq1$ and $|b|=|\sin\psi|\leq1$. It follows from~\eqref{eq:two_pass_gain_difference} that $\Gamma^\star/\Gamma_{\rm P}^\star\leq1+1/\sqrt{2}$, with equality at $\psi=\pm\pi/2$ modulo $2\pi$. Hence, DM-GPA achieves its maximum array gain when the two channel coefficients are in phase, whereas its relative improvement over conventional PASS is largest when they are in quadrature, reaching approximately $70.7\%$.

Since $\psi$ depends on both the element spacing and the user location as shown in~\eqref{eq:physical_phase}, we next investigate the impact of element spacing on the spatially averaged array gain.

\subsection{Impact of Element Spacing on the Average Array Gain}
For a user equidistant from the two elements, the two channels have equal amplitudes. However, the phase difference $\beta_{\rm g}\Delta$ introduced by in-waveguide propagation may prevent DM-GPA from realizing MRT. Since this phase difference depends only on the element spacing, we can eliminate it for all user locations by setting
\begin{equation}
  \Delta=m\lambda_{\rm g},\qquad m\in\mathbb Z_{+}.
  \label{eq:matched_spacing}
\end{equation}
With this choice of $\Delta$, the phase difference between the two channel coefficients reduces to $\psi=k_0(r_2-r_1)$ modulo $2\pi$. Thus, for $r_1=r_2$, setting $q_2=1$ realizes MRT regardless of $m$. For other user locations, the choice of $m$ affects the free-space path difference and hence the achievable array gain.

Consider a user at a fixed perpendicular distance $H$ from the waveguide, as illustrated in Fig.~\ref{fig:system_model}. Let $x$ denote the user's coordinate along the waveguide relative to the first element and assume that $x$ is uniformly distributed over $[0,\Delta]$. The distances from the two elements to the user are
\begin{subequations}
\label{eq:two_distances}
\begin{align}
  r_1(x)&=\sqrt{H^2+x^2},
  \label{eq:first_distance}\\
  r_2(x)&=\sqrt{H^2+(\Delta-x)^2}.
  \label{eq:second_distance}
\end{align}
\end{subequations}
For $\Delta\ll H$, the two channel amplitudes are approximately equal throughout the interval. We thus set $\eta=1$ and retain the exact distances in~\eqref{eq:two_distances} to evaluate $\psi$. Averaging the normalized array gain in~\eqref{eq:phase_gain} over $x$ yields
\begin{equation}
  \overline{G}(\Delta)=\frac{1}{\Delta}\int_0^\Delta
  F\!\left(k_0|r_2(x)-r_1(x)|\right)\,\mathrm dx,
  \label{eq:spatial_average}
\end{equation}
where we have used the fact that $F(\psi)$ is an even function.

To express the average over a common normalized interval, let $u=x/\Delta$ and define the absolute path difference as follows:
\begin{equation}
  d(u,\Delta)\triangleq\left|\sqrt{H^2+\Delta^2(1-u)^2}
  -\sqrt{H^2+\Delta^2u^2}\right|.
  \label{eq:path_difference}
\end{equation}
Accordingly, we can rewrite~\eqref{eq:spatial_average} as follows:
\begin{equation}
  \overline{G}(\Delta)=\int_0^1 F\!\left(k_0d(u,\Delta)\right)\,\mathrm du.
  \label{eq:normalized_average}
\end{equation}
For any fixed $u\neq1/2$, $d(u,\Delta)$ increases with $\Delta$. Since $F(\psi)$ decreases over $[0,\pi]$, increasing the element spacing reduces the average array gain as long as the maximum path difference does not exceed $\lambda/2$. The following lemma characterizes the corresponding range of element spacings.

\begin{lemma}
\label{lem:spacing}
For equal channel amplitudes, the right-hand side of~\eqref{eq:normalized_average} is strictly decreasing in $\Delta$ over $(0,\Delta_{\rm c}]$, where
\begin{equation}
  \Delta_{\rm c}\triangleq\sqrt{H\lambda+\frac{\lambda^2}{4}}.
  \label{eq:critical_spacing}
\end{equation}
If $\lambda_{\rm g}\leq\Delta_{\rm c}$, setting $\Delta=\lambda_{\rm g}$ maximizes the average array gain among all spacings in~\eqref{eq:matched_spacing} satisfying $\Delta\leq\Delta_{\rm c}$.
\end{lemma}
\begin{proof}
See Appendix~\ref{app:spacing_proof} for more details.
\end{proof}

\begin{remark}
\label{rem:critical_spacing}
The maximum path difference occurs when the user is directly below either element, i.e., $x=0$ or $x=\Delta$. At the critical spacing $\Delta_{\rm c}$ in~\eqref{eq:critical_spacing}, this difference reaches $\lambda/2$. Denote the corresponding maximum phase difference by $\psi_{\max}(\Delta)\triangleq k_0(\sqrt{H^2+\Delta^2}-H)$. Since $\psi_{\max}(\Delta)$ is convex in $\Delta$ and satisfies $\psi_{\max}(0)=0$ and $\psi_{\max}(\Delta_{\rm c})=\pi$, we have $\psi_{\max}(\Delta)\leq\pi\Delta/\Delta_{\rm c}$. Recalling that $F(\psi)$ decreases over $[0,\pi]$ and that the normalized MRT bound is $2$, we obtain
\begin{equation}
  \frac{\overline{G}(\Delta)}{2}
  \geq\min_{u\in[0,1]}\frac{F(k_0d(u,\Delta))}{2}
  \geq\frac12F\!\left(\pi\frac{\Delta}{\Delta_{\rm c}}\right).
  \label{eq:two_uniform_mrt_bound}
\end{equation}
The lower bound in~\eqref{eq:two_uniform_mrt_bound} depends only on the normalized element spacing $\Delta/\Delta_{\rm c}$. In particular, if the spacing in~\eqref{eq:matched_spacing} satisfies $\Delta\leq\Delta_{\rm c}/2$, DM-GPA achieves at least $F(\pi/2)/2\approx85.4\%$ of the MRT bound for all $x\in[0,\Delta]$.
\end{remark}

\subsection{Joint Radiation Coefficient Adjustment for MRT}
\label{subsec:two_joint_mrt}
In the preceding analysis, we optimized $q_2$ with $q_1$ fixed at resonance. As shown in Remark~\ref{rem:two_mrt}, for $\eta>0$, this design realizes MRT only when $\eta=\cos\psi$. We now investigate whether jointly adjusting both radiation coefficients enables DM-GPA to realize MRT over a wider range of user locations.

For $g_1,g_2\neq0$, it follows from the equality condition in~\eqref{eq:ideal_bound} that DM-GPA realizes MRT if and only if
\begin{equation}
  \frac{q_2}{q_1}=\frac{g_2^*}{g_1^*}=\eta\exp(\mathrm{j}\psi).
  \label{eq:two_joint_mrt_ratio}
\end{equation}
According to~\eqref{eq:two_joint_mrt_ratio}, MRT specifies only the amplitude ratio and phase difference between the two radiation coefficients. For $q_1=1$, the ratio $q_2/q_1$ is confined to the Lorentzian circle. When both coefficients are adjustable, their ratio need not lie on this circle. For $\sin\psi\neq0$, this additional flexibility allows DM-GPA to adjust the power allocation between the two elements while maintaining phase alignment at the user.

\begin{lemma}
\label{lem:two_joint_mrt}
When both radiation coefficients are continuously adjustable, DM-GPA can realize MRT for any channel amplitude ratio $\eta>0$ if $\sin\psi\neq0$. In this case, the optimal phase parameters are uniquely determined by
\begin{equation}
  \tan\delta_1^\star=\frac{\cos\psi-\eta}{\sin\psi},\qquad
  \tan\delta_2^\star=\frac{\eta^{-1}-\cos\psi}{\sin\psi}.
  \label{eq:two_joint_mrt_phases}
\end{equation}
For $\sin\psi=0$, MRT is achievable if and only if $g_1=g_2$.
\end{lemma}
\begin{proof}
Since both channel coefficients are nonzero, realizing MRT requires $q_1,q_2\neq0$. In this case, it follows from~\eqref{eq:lorentzian} that $1/q_n=1-\mathrm{j}\tan\delta_n$ for $n\in\{1,2\}$. Rewriting~\eqref{eq:two_joint_mrt_ratio} as $1/q_1=\eta\exp(\mathrm{j}\psi)/q_2$ and equating the real and imaginary parts of both sides, we obtain
\begin{subequations}
\label{eq:two_joint_mrt_system}
\begin{align}
  1&=\eta(\cos\psi+\sin\psi\tan\delta_2),\label{eq:two_joint_mrt_real}\\
  \tan\delta_1&=\eta(\cos\psi\tan\delta_2-\sin\psi).\label{eq:two_joint_mrt_imag}
\end{align}
\end{subequations}
For $\sin\psi\neq0$, solving~\eqref{eq:two_joint_mrt_system} yields~\eqref{eq:two_joint_mrt_phases}, which uniquely determines $\delta_1^\star$ and $\delta_2^\star$ in $(-\pi/2,\pi/2)$. For $\sin\psi=0$,~\eqref{eq:two_joint_mrt_real} reduces to $1=\eta\cos\psi$, which requires $\eta=1$ and $\psi=0$ modulo $2\pi$. In this case, setting $q_1\!=\!q_2=1$ realizes MRT.
\end{proof}

It follows from Lemma~\ref{lem:two_joint_mrt} that DM-GPA can realize MRT with probability one if the channel phase difference is continuously distributed. For equal channel amplitudes and $0<|\psi|<\pi$,~\eqref{eq:two_joint_mrt_phases} yields $\delta_1^\star=-\psi/2$ and $\delta_2^\star=\psi/2$. Thus, each activated element compensates for half of the phase difference, which enables coherent combining with equal power allocation.

We further investigate how to select the element spacing such that DM-GPA can realize MRT at any user location between the two elements. Since Lemma~\ref{lem:two_joint_mrt} holds for any $\eta>0$, we use the exact channel amplitude ratio $\eta=r_1(x)/r_2(x)$, where $r_1(x)$ and $r_2(x)$ are defined in~\eqref{eq:two_distances}.

\begin{corollary}
\label{cor:two_joint_spacing}
Suppose that $\Delta=m\lambda_{\rm g}$, $m\in\mathbb Z_{+}$, and both radiation coefficients are continuously adjustable. DM-GPA can realize MRT at every $x\in[0,\Delta]$ by adapting $q_1$ and $q_2$ to the user location if and only if $\Delta<\Delta_{\rm c}$, where $\Delta_{\rm c}$ is defined in~\eqref{eq:critical_spacing}.
\end{corollary}
\begin{proof}
For $\Delta=m\lambda_{\rm g}$, we have $\psi=k_0[r_2(x)-r_1(x)]$ modulo $2\pi$. If $\Delta<\Delta_{\rm c}$, it follows from Remark~\ref{rem:critical_spacing} that $|r_2(x)-r_1(x)|<\lambda/2$ for all $x\in[0,\Delta]$. Hence, $\sin\psi\neq0$ except at $x=\Delta/2$, where $g_1=g_2$. By Lemma~\ref{lem:two_joint_mrt}, DM-GPA can realize MRT in both cases.

Conversely, if $\Delta\geq\Delta_{\rm c}$, the path difference $r_2(x)-r_1(x)$ decreases continuously from $\sqrt{H^2+\Delta^2}-H\geq\lambda/2$ at $x=0$ to zero at $x=\Delta/2$. Hence, there exists at least one user location where the path difference equals $\lambda/2$ and the two channel coefficients are in phase opposition. According to Lemma~\ref{lem:two_joint_mrt}, DM-GPA cannot realize MRT at such a location.
\end{proof}

\begin{remark}
\label{rem:two_joint_mrt_limit}
When the two channel coefficients are in phase with unequal amplitudes or in phase opposition, DM-GPA can still approach the MRT bound arbitrarily closely. In either case, let $c=g_2^*/g_1^*=\eta\cos\psi\in\mathbb R\setminus\{0,1\}$. Setting $\tan\delta_1=c\tau$ and $\tan\delta_2=\tau$ for $\tau>0$, we obtain
\begin{equation}
  \lim_{\tau\to\infty}\frac{q_2}{q_1}
  =\lim_{\tau\to\infty}\frac{1-\mathrm{j}c\tau}{1-\mathrm{j}\tau}
  =c=\frac{g_2^*}{g_1^*}.
  \label{eq:two_joint_mrt_limit}
\end{equation}
It follows from~\eqref{eq:general_gain} that $G(\mathbf q)\to |g_1+cg_2|^2/(1+c^2)=G_{\rm ideal}$. Combining this result with Lemma~\ref{lem:two_joint_mrt}, we have $G_{\rm D}^{\star}=G_{\rm ideal}$ for any two nonzero channel coefficients. In the above two cases, no feasible pair of radiation coefficients attains this supremum. Moreover, as $\tau\to\infty$, both $|q_1|$ and $|q_2|$ approach zero. Consequently, the BS must increase the amplitude scaling factor $\xi$ in~\eqref{eq:amplitude_scaling} without bound to maintain the fixed total radiated power $P_{\rm t}$.
\end{remark}

\section{Array Gain and MRT Achievability With Multiple Elements}
\label{sec:multi_element}
For two elements with continuously adjustable radiation coefficients, DM-GPA can attain the MRT bound or approach it arbitrarily closely. We now extend the analysis to $N$ elements and consider both continuous and $B$-bit control.

\subsection{Optimal Radiation Coefficients and the MRT Bound}
\label{subsec:optimal_structure}
To realize MRT with $N>2$ elements, the radiation coefficients must satisfy~\eqref{eq:two_joint_mrt_ratio} simultaneously for all pairs of elements with nonzero channel coefficients. For a given $\mathbf q\neq\mathbf 0$, define
\begin{align}
  S(\mathbf q)\triangleq\sum_{n=1}^{N}g_nq_n,\quad
  D(\mathbf q)\triangleq\sum_{n=1}^{N}|q_n|^2.
  \label{eq:cached_sums}
\end{align}
For notational convenience, we omit the dependence of $S$ and $D$ on $\mathbf q$. It follows from~\eqref{eq:general_gain} that $G(\mathbf q)=|S|^2/D$. By completing the square, we can express the array gain loss w.r.t.~MRT as follows:
\begin{equation}
  G_{\rm ideal}-G(\mathbf q)
  =\min_{c\in\mathbb C}\sum_{n=1}^{N}|g_n^*-cq_n|^2,
  \label{eq:multi_mrt_loss}
\end{equation}
where the minimum is attained at $c=S^*/D$.

\subsubsection{Conditions for Realizing MRT}
For a nonzero channel vector, it follows from~\eqref{eq:multi_mrt_loss} that DM-GPA realizes MRT if and only if $q_n=\alpha g_n^*$ for all $n\in\mathcal N$ and some $\alpha=1/c\neq0$. Substituting $q_n=\alpha g_n^*$ into~\eqref{eq:lorentzian_circle_identity} yields
\begin{equation}
  |\alpha|^2|g_n|^2=\operatorname{Re}\{\alpha g_n^*\},
  \quad n\in\mathcal N.
  \label{eq:multi_mrt_condition}
\end{equation}
For two elements, Remark~\ref{rem:two_joint_mrt_limit} shows that DM-GPA can approach the MRT bound arbitrarily closely even when~\eqref{eq:multi_mrt_condition} cannot be satisfied. We further investigate whether this property holds for $N>2$ elements.

\begin{theorem}
\label{thm:multi_mrt}
Consider DM-GPA with continuous control and a given channel vector. Define $\mathcal Z\triangleq\{0,g_1^*,\ldots,g_N^*\}$ in the complex plane.
\begin{enumerate}[label=\textnormal{(\roman*)},leftmargin=2.1em,itemsep=1pt,topsep=2pt]
  \item If all points in $\mathcal Z$ lie on a circle centered at $c/2$, DM-GPA realizes MRT by setting $q_n=g_n^*/c$ for all $n\in\mathcal N$.
  \item If $\mathcal Z$ consists of at least three distinct collinear points, then $G_{\rm D}^{\star}=G_{\rm ideal}$. In this case, approaching the MRT bound arbitrarily closely requires $|q_n|\to0$ for all $n\in\mathcal N$. Consequently, for a fixed $P_{\rm t}$, any finite upper bound on $\xi$ results in a strictly positive array gain loss w.r.t.~MRT.
  \item If the points in $\mathcal Z$ are neither concyclic nor collinear, then $G_{\rm D}^{\star}\!<\!\!G_{\rm ideal}$, which implies an irreducible array gain loss.
\end{enumerate}
\end{theorem}
\begin{proof}
Substituting $\alpha=1/c$ into~\eqref{eq:multi_mrt_condition} and completing the square yields $|g_n^*-c/2|=|c|/2$ for all $n\in\mathcal N$. Hence, DM-GPA realizes MRT if and only if all points in $\mathcal Z$ lie on a common circle, which proves (i).

In case (ii), no circle passes through three distinct collinear points. Hence, DM-GPA cannot realize MRT. Since $0\in\mathcal Z$, we can write $g_n^*=v_n\exp(\mathrm{j}\theta)$ with $v_n\in\mathbb R$. For sufficiently small $t>0$, choose $q_n(t)=[1-\exp(-\mathrm{j}2tv_n)]/2\in\mathcal Q_{\rm L}$ and $c=\exp(\mathrm{j}\theta)/(\mathrm{j}t)$. Since $q_n(t)/t\to\mathrm{j}v_n$ as $t\to0$, we have $cq_n(t)\to g_n^*$. It follows from~\eqref{eq:multi_mrt_loss} that $G(\mathbf q(t))\to G_{\rm ideal}$.

To establish the necessity of $|q_n|\to0$ in case (ii), consider any sequence of feasible vectors $\mathbf q^{(k)}$ such that $G(\mathbf q^{(k)})\to G_{\rm ideal}$. Let $c_k$ attain the minimum in~\eqref{eq:multi_mrt_loss} for $\mathbf q^{(k)}$. Then $c_kq_n^{(k)}\to g_n^*$ for all $n$. We must have $|c_k|\to\infty$. Otherwise, by the compactness of $\mathcal Q_{\rm L}^N$, a subsequence of $(c_k,\mathbf q^{(k)})$ would converge to a pair satisfying $cq_n=g_n^*$ for all $n$. This contradicts the fact that DM-GPA cannot realize MRT in case (ii). Hence, $|q_n^{(k)}|\to0$ for all $n\in\mathcal N$. It follows from~\eqref{eq:amplitude_scaling} that the BS must increase $\xi$ without bound to maintain the fixed total radiated power $P_{\rm t}$.

To prove (iii), suppose that $G_{\rm D}^{\star}=G_{\rm ideal}$. Since no circle contains all points in $\mathcal Z$, the MRT bound cannot be attained. Following the above argument, consider a subsequence along which $c_k/|c_k|\to\exp(\mathrm{j}\theta)$. By~\eqref{eq:lorentzian_circle_identity}, $\operatorname{Re}\{\exp(-\mathrm{j}\theta)g_n^*\}=\lim_{k\to\infty}|c_kq_n^{(k)}|^2/|c_k|=0$ for all $n$. Hence, all points in $\mathcal Z$ are collinear, which contradicts the assumption in (iii).
\end{proof}

For two elements, DM-GPA can always attain or approach the MRT bound arbitrarily closely. For $N>2$, however, the Lorentzian constraint may impose an irreducible array gain loss w.r.t.~MRT. Theorem~\ref{thm:multi_mrt} provides a geometric criterion for identifying such channel realizations without optimizing the radiation coefficients.

\subsubsection{Joint Radiation Coefficient Design}
We next investigate how closely DM-GPA can approach the MRT bound by jointly adjusting the $N$ radiation coefficients. Let $\mathcal W$ denote the feasible set of each radiation coefficient, i.e., $\mathcal W=\mathcal Q_{\rm L}$ for continuous control and $\mathcal W=\mathcal Q_{B}$ for $B$-bit control. In particular, $B=1$ corresponds to conventional PASS.

As shown in~\eqref{eq:power_allocation}, adjusting the amplitude of one radiation coefficient affects the power allocated to the other activated elements. To decouple the $N$ radiation coefficients, we apply the quadratic transform~\cite{shen2018fractional}. Specifically, setting $c=\zeta^*$ in~\eqref{eq:multi_mrt_loss} and expanding the squared magnitudes yields
\begin{subequations}
\label{eq:transform_definitions}
\begin{align}
  G(\mathbf q)
  &=\max_{\zeta\in\mathbb C}\left(2\operatorname{Re}\{\zeta^*S\}-|\zeta|^2D\right)
  \label{eq:quadratic_transform}\\
  &=\max_{\zeta\in\mathbb C}\sum_{n=1}^N 2\operatorname{Re}\{a_n(\zeta)q_n\},
  \label{eq:separable_transform}
\end{align}
\end{subequations}
where~\eqref{eq:separable_transform} follows from~\eqref{eq:cached_sums} and~\eqref{eq:lorentzian_circle_identity}, and
\begin{equation}
  a_n(\zeta)\triangleq\zeta^*g_n-|\zeta|^2/2.
  \label{eq:transform_coefficient}
\end{equation}

For a given $\zeta$, each term in~\eqref{eq:separable_transform} depends on only one radiation coefficient. Hence, we can maximize each term independently. In particular, define
\begin{subequations}
\label{eq:envelope_definitions}
\begin{align}
  \phi_n(\zeta;\mathcal W)
  &\triangleq\max_{w\in\mathcal W}2\operatorname{Re}\{a_n(\zeta)w\},
  \label{eq:element_envelope}\\
  \Phi(\zeta;\mathcal W)&\triangleq\sum_{n=1}^N\phi_n(\zeta;\mathcal W).
  \label{eq:aggregate_envelope}
\end{align}
\end{subequations}
It follows from~\eqref{eq:separable_transform} and~\eqref{eq:envelope_definitions} that $G_{\rm D}^{\star}=\sup_{\zeta\in\mathbb C}\Phi(\zeta;\mathcal Q_{\rm L})$ and $G_B^{\star}=\max_{\zeta\in\mathbb C}\Phi(\zeta;\mathcal Q_{B})$.
For $\zeta\neq0$, completing the square in~\eqref{eq:element_envelope} using~\eqref{eq:lorentzian_circle_identity} yields
\begin{equation}
  \phi_n(\zeta;\mathcal W)=|g_n|^2-|\zeta|^2\min_{w\in\mathcal W}
  \left|w-\frac{g_n^*}{\zeta^*}\right|^2.
  \label{eq:projection_distance}
\end{equation}
Thus, for the $n$th element, we select the radiation coefficient in $\mathcal W$ closest to $g_n^*/\zeta^*$. Since $0\!\in\!\!\mathcal W$, this selection also determines which elements are activated. Hence, the joint design of the $N$ radiation coefficients reduces to a search over a single complex variable $\zeta$ under both continuous and $B$-bit control.

\subsection{Array Gain Bounds and Scaling Laws}
\label{subsec:multi_gain_analysis}
Having established the conditions for realizing MRT, we further investigate how closely DM-GPA can approach the MRT bound when these conditions are not satisfied.

\subsubsection{Impact of Element Spacing and Array Aperture}
\label{subsec:multi_phase_spread}
We first investigate how the phase differences among the channel coefficients affect the array gain.

\begin{lemma}
\label{lem:multi_phase_spread}
Let $g_n=\rho\exp(-\mathrm{j}\psi_n)$ for all $n\in\mathcal N$, where $\rho>0$. Denote the shortest interval containing all $\psi_n$ modulo $2\pi$ by $[\psi_0-\Omega/2,\psi_0+\Omega/2]$. If $\Omega<\pi$, the array gain of DM-GPA with continuous control satisfies
\begin{equation}
  1-\tan^4\!\left(\frac{\Omega}{4}\right)
  \leq\frac{G_{\rm D}^{\star}}{G_{\rm ideal}}\leq1.
  \label{eq:multi_phase_efficiency_bound}
\end{equation}
\end{lemma}
\begin{proof}
See Appendix~\ref{app:multi_phase_spread_proof} for more details.
\end{proof}

\begin{remark}
\label{rem:multi_phase_spread}
Setting $\delta_n=\psi_n-\psi_0$ enables coherent combining at the user. For equal channel amplitudes, any remaining loss w.r.t.~MRT is due to unequal power allocation, since the required phase shifts determine the radiation amplitudes $|q_n|=\cos\delta_n$. It follows from Lemma~\ref{lem:multi_phase_spread} that DM-GPA can achieve more than $97\%$ of the MRT bound for $\Omega\leq\pi/2$.
\end{remark}

We next investigate how to limit $\Omega$ as $N$ increases. Consider $N$ uniformly spaced elements with $x_n=(n-1)\Delta$ and array aperture $L=(N-1)\Delta$. According to~\eqref{eq:channel}, $\psi_n=\beta_{\rm g}(n-1)\Delta+k_0r_n$ modulo $2\pi$. For any $m\in\mathbb Z_{+}$, the in-waveguide phase can be equivalently expressed as $2\pi(n-1)(\Delta/\lambda_{\rm g}-m)$. Hence, we have
\begin{equation}
  \Omega\leq2\pi(N-1)\left|\frac{\Delta}{\lambda_{\rm g}}-m\right|
  +\frac{2\pi}{\lambda}(r_{\max}-r_{\min}),
  \label{eq:multi_total_phase_span}
\end{equation}
where $r_{\max}=\max_n r_n$ and $r_{\min}=\min_n r_n$. The two terms in~\eqref{eq:multi_total_phase_span} account for the phase differences introduced by in-waveguide and free-space propagation, respectively. In particular, the phase difference due to a spacing error $|\Delta-m\lambda_{\rm g}|$ accumulates along the waveguide. Hence, to keep the first term fixed, the allowable spacing error decreases in proportion to $1/(N-1)$.

As in~\eqref{eq:matched_spacing}, setting $\Delta=m\lambda_{\rm g}$ eliminates the phase difference due to in-waveguide propagation. To further investigate the impact of the array aperture, consider a user at a perpendicular distance $H$ from the waveguide with $x=L/2$. Since $r_n=\sqrt{H^2+(x_n-L/2)^2}$, we have
\begin{equation}
  \Omega\leq\frac{2\pi}{\lambda}
  \left(\sqrt{H^2+\frac{L^2}{4}}-H\right)\leq\frac{\pi L^2}{4\lambda H}.
  \label{eq:multi_aperture_phase_span}
\end{equation}
For $L\ll H$, the channel amplitudes are approximately equal. Under the equal-amplitude model, combining~\eqref{eq:multi_aperture_phase_span} with Lemma~\ref{lem:multi_phase_spread} shows that $G_{\rm D}^{\star}\geq(1-\varepsilon_{\rm L})G_{\rm ideal}$ for $0<\varepsilon_{\rm L}<1$ if
\begin{equation}
  L\leq4\sqrt{\frac{\lambda H}{\pi}\arctan\!\left(\varepsilon_{\rm L}^{1/4}\right)}.
  \label{eq:multi_aperture_design_condition}
\end{equation}
For a given loss tolerance, the upper bound on $L$ in~\eqref{eq:multi_aperture_design_condition} scales with $\sqrt{\lambda H}$. Hence, increasing $H$ allows a larger aperture for the same relative gain, at the expense of increased free-space path loss.

\subsubsection{Array Gain Scaling with the Number of Elements}
\label{subsec:multi_gain_scaling}
For a fixed element spacing, increasing $N$ enlarges the array aperture. The channel amplitudes may then differ significantly and $\Omega$ may exceed $\pi$. Hence, the conditions of Lemma~\ref{lem:multi_phase_spread} may no longer hold. We therefore investigate how the array gain scales with $N$ for arbitrary channel amplitudes and phases.

To derive a lower bound for arbitrary channels, we revisit the construction in the proof of Theorem~\ref{thm:multi_mrt}. In case (ii), the channel coefficients determine the real weights $v_n$ through $g_n^*=v_n\exp(\mathrm{j}\theta)$. We now allow these weights to be optimized. Specifically, for a nonzero real vector $\mathbf v=[v_1,\ldots,v_N]^{\rm T}$ and sufficiently small $t>0$, choose
\begin{equation}
  q_n(t)=\sin^2(tv_n)
  +\mathrm{j}\sin(tv_n)\cos(tv_n).
  \label{eq:boundary_feasible_sequence}
\end{equation}
These coefficients satisfy~\eqref{eq:lorentzian_circle_identity}. Since $q_n(t)=\mathrm{j}tv_n+\mathcal O(t^2)$, it follows from~\eqref{eq:general_gain} that
\begin{equation}
  \lim_{t\to0}G(\mathbf q(t))
  =\frac{|\sum_{n=1}^N g_nv_n|^2}{\sum_{n=1}^N v_n^2}.
  \label{eq:multi_real_rayleigh}
\end{equation}
Thus, DM-GPA can approach the array gain of any real-valued beamforming vector. Let $\mathbf g=[g_1,\ldots,g_N]^{\rm T}$ and $\mathbf C=[\operatorname{Re}\{\mathbf g\},\operatorname{Im}\{\mathbf g\}]$. Rewriting the numerator in~\eqref{eq:multi_real_rayleigh} as $\mathbf v^{\rm T}\mathbf C\mathbf C^{\rm T}\mathbf v$ and maximizing the resulting Rayleigh quotient w.r.t.~$\mathbf v$, we obtain
\begin{align}
  G_{\rm bd}
  &\triangleq\lambda_{\max}\!\left(\mathbf C^{\rm T}\mathbf C\right)=\frac{G_{\rm ideal}+|\sum_{n=1}^N g_n^2|}{2},
  \label{eq:boundary_gain}
\end{align}
 Based on the above analysis, we establish the following bounds on the array gain of DM-GPA.

\begin{lemma}
\label{lem:multi_gain_scaling}
For any given channel vector, the array gain of DM-GPA with continuous control satisfies
\begin{equation}
  \frac{1}{2}\left(1+\frac{|\sum_{n=1}^N g_n^2|}{G_{\rm ideal}}\right)
  \leq\frac{G_{\rm D}^{\star}}{G_{\rm ideal}}\leq1.
  \label{eq:multi_general_gain_bound}
\end{equation}
In particular, if $|g_n|=\rho$ for all $n\in\mathcal N$, the array gain relative to single-element transmission satisfies
\begin{equation}
  \frac{N}{2}\leq\frac{G_{\rm D}^{\star}}{\rho^2}\leq N.
  \label{eq:multi_equal_amplitude_scaling}
\end{equation}
\end{lemma}
\begin{proof}
The feasible design in~\eqref{eq:boundary_feasible_sequence} implies $G_{\rm D}^{\star}\geq G_{\rm bd}$. Combining~\eqref{eq:boundary_gain} with~\eqref{eq:ideal_bound} yields~\eqref{eq:multi_general_gain_bound}. For equal channel amplitudes, substituting $G_{\rm ideal}=N\rho^2$ into $G_{\rm ideal}/2\leq G_{\rm D}^{\star}\leq G_{\rm ideal}$ gives~\eqref{eq:multi_equal_amplitude_scaling}.
\end{proof}

\begin{remark}
\label{rem:multi_gain_scaling}
Lemma~\ref{lem:multi_gain_scaling} shows that even in case (iii) of Theorem~\ref{thm:multi_mrt}, the array gain loss w.r.t.~MRT is at most $3$~dB. Hence, DM-GPA preserves the array gain scaling of MRT.

In particular, consider equal-amplitude channels $g_n=\rho\exp(-\mathrm{j}\psi_n)$, where $\rho>0$ and the phases $\psi_n$ are independently and uniformly distributed over $[0,2\pi)$. Since $\mathbb E[\exp(-\mathrm{j}2\psi_n)]=0$, it follows from the strong law of large numbers that
\begin{equation}
  \lim_{N\to\infty}\frac{\left|\sum_{n=1}^N g_n^2\right|}{G_{\rm ideal}}
  =\lim_{N\to\infty}\left|\frac{1}{N}\sum_{n=1}^N e^{-\mathrm{j}2\psi_n}\right|=0.
  \label{eq:random_phase_average}
\end{equation}
Hence, the lower bound $G_{\rm bd}/G_{\rm ideal}$ in~\eqref{eq:multi_general_gain_bound} converges almost surely to $1/2$ as $N\to\infty$.

For a fixed user location, $G_{\rm D}^{\star}$ scales linearly with $N$ as more elements are deployed within a fixed aperture. When the waveguide is extended at a fixed element spacing, $G_{\rm D}^{\star}$ approaches a finite limit since the channel power gains in~\eqref{eq:channel} decay as $1/n^2$.
\end{remark}

\subsubsection{Loss Due to Finite Control Resolution}
\label{subsec:multi_resolution_loss}
The bounds in Lemmas~\ref{lem:multi_phase_spread} and~\ref{lem:multi_gain_scaling} assume continuous control. We next investigate how many bits are sufficient to approach the array gain achieved with continuous control. Since $\mathcal Q_{B}\subset\mathcal Q_{B+1}\subset\mathcal Q_{\rm L}$, $G_B^{\star}$ is nondecreasing in $B$. Moreover, any nonzero $\mathbf q$ feasible under continuous control can be approximated arbitrarily closely as $B$ increases. By the continuity of~\eqref{eq:general_gain} at $\mathbf q\neq\mathbf0$, we have $G_B^{\star}\to G_{\rm D}^{\star}$ as $B\to\infty$.

To quantify the additional loss for a finite $B$, we first consider the $n$th element. For a given $\zeta$, substituting $w=(1+\exp(\mathrm{j}\theta))/2$ into~\eqref{eq:element_envelope} yields the objective function $\operatorname{Re}\{a_n(\zeta)\}+\operatorname{Re}\{a_n(\zeta)\exp(\mathrm{j}\theta)\}$. With continuous control, the second term can attain $|a_n(\zeta)|$. With $B$-bit control, rounding the optimal $\theta$ to the nearest multiple of $2\pi/2^B$ introduces an angular error of at most $\pi/2^B$. Hence, we have
\begin{equation}
  \phi_n(\zeta;\mathcal Q_{\rm L})-\phi_n(\zeta;\mathcal Q_{B})\leq|a_n(\zeta)|
  \left[1-\cos\!\left(\frac{\pi}{2^B}\right)\right].
  \label{eq:multi_element_quantization_loss}
\end{equation}
To bound the total loss due to quantization, we sum~\eqref{eq:multi_element_quantization_loss} over all $N$ elements at a maximizer of $\Phi(\zeta;\mathcal Q_{\rm L})$. Such a finite maximizer need not exist, as illustrated by case (ii) of Theorem~\ref{thm:multi_mrt}.

\begin{lemma}
\label{lem:multi_resolution_loss}
Suppose that $\Phi(\zeta;\mathcal Q_{\rm L})$ attains its supremum at a finite $\zeta^\star$. Then the additional array gain loss due to $B$-bit control satisfies
\begin{equation}
  0\leq G_{\rm D}^{\star}-G_B^{\star}\leq\left[1-\cos\!\left(\frac{\pi}{2^B}\right)\right]
  \sum_{n=1}^N|a_n(\zeta^\star)|,
  \label{eq:multi_quantization_loss_bound}
\end{equation}
where $a_n(\zeta)$ is defined in~\eqref{eq:transform_coefficient}.
\end{lemma}
\begin{proof}
By~\eqref{eq:aggregate_envelope}, $G_{\rm D}^{\star}=\Phi(\zeta^\star;\mathcal Q_{\rm L})$ and $G_B^{\star}\geq\Phi(\zeta^\star;\mathcal Q_{B})$. Hence, summing~\eqref{eq:multi_element_quantization_loss} over all $n\in\mathcal N$ at $\zeta=\zeta^\star$ yields the upper bound in~\eqref{eq:multi_quantization_loss_bound}. The lower bound follows from~\eqref{eq:performance_hierarchy}.
\end{proof}

\begin{remark}
\label{rem:multi_resolution_loss}
Using $1-\cos(\pi/2^B)\leq\pi^2/(2\,4^B)$ in~\eqref{eq:multi_quantization_loss_bound}, we obtain an upper bound proportional to $4^{-B}$. Thus, each additional control bit reduces this bound by a factor of four. In particular, to ensure $(G_{\rm D}^{\star}-G_B^{\star})/G_{\rm ideal}\leq\varepsilon_{\rm q}$ for a given $\varepsilon_{\rm q}>0$, it suffices to choose
\begin{equation}
  B\geq\left\lceil\frac12\log_2\!\left(
  \frac{\pi^2\sum_{n=1}^N|a_n(\zeta^\star)|}
       {2\varepsilon_{\rm q}G_{\rm ideal}}\right)\right\rceil.
  \label{eq:multi_resolution_design_condition}
\end{equation}
\end{remark}

Combining Lemmas~\ref{lem:multi_gain_scaling} and~\ref{lem:multi_resolution_loss}, we have $G_B^{\star}\geq(1/2-\varepsilon_{\rm q})G_{\rm ideal}$ whenever a finite $\zeta^\star$ exists and $B$ satisfies~\eqref{eq:multi_resolution_design_condition}. Under the same conditions, if the array aperture also satisfies~\eqref{eq:multi_aperture_design_condition} for the equal-amplitude deployment considered above, then $G_B^{\star}\geq(1-\varepsilon_{\rm L}-\varepsilon_{\rm q})G_{\rm ideal}$. Thus, for a target relative loss $\varepsilon$, we can first choose $L$ to limit the loss due to the Lorentzian constraint to $\varepsilon_{\rm L}<\varepsilon$ and then select $B$ such that $\varepsilon_{\rm q}\leq\varepsilon-\varepsilon_{\rm L}$.

\section{Numerical Results}
\label{sec:numerical_results}
We now validate the theoretical analysis through numerical simulations and demonstrate the performance advantage of DM-GPA over conventional PASS in terms of array gain and achievable rate.

\begin{figure*}[!t]
\centering
\subfloat[Adjustment of $q_2$ with $q_1=1$.]{\includegraphics[width=0.325\textwidth]{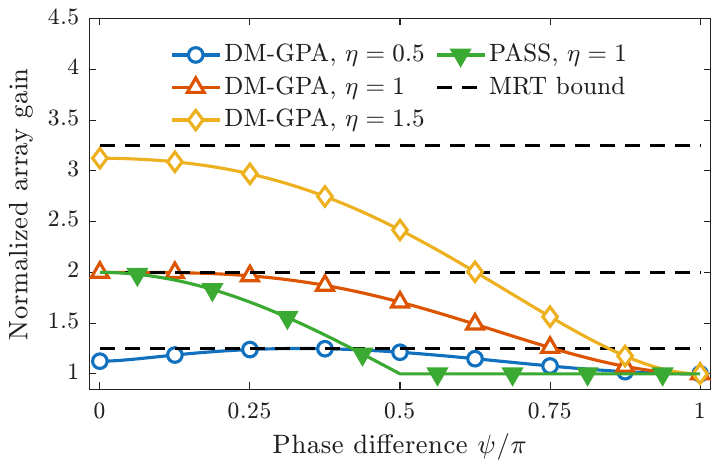}}
\hfil
\subfloat[Average and minimum of $G/G_{\rm ideal}$ over $x$.]{\includegraphics[width=0.325\textwidth]{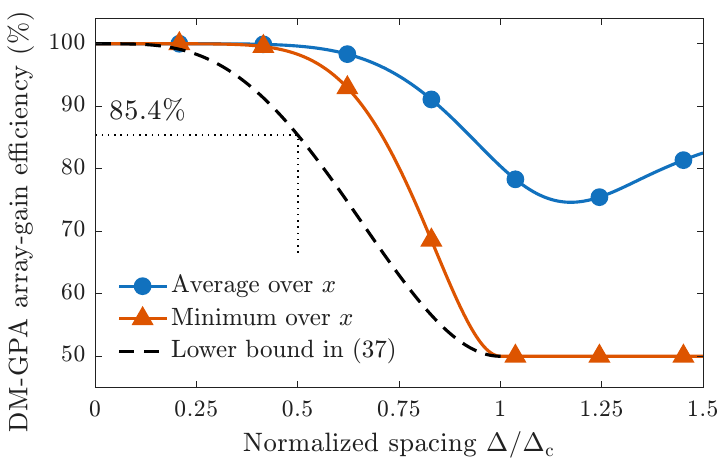}}
\hfil
\subfloat[Joint adjustment of $q_1$ and $q_2$.]{\includegraphics[width=0.325\textwidth]{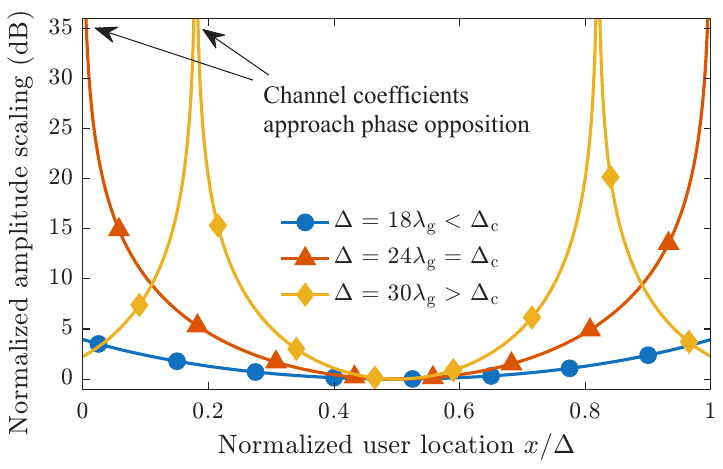}}
\caption{Array gain and amplitude scaling for two elements. The markers in (b) indicate $\Delta=m\lambda_{\rm g}$. In (c), $H$ is chosen such that $\Delta_{\rm c}=24\lambda_{\rm g}$.}
\label{fig:two_element}
\end{figure*}

\subsection{Simulation Setup}
\label{subsec:simulation_setup}
Unless otherwise specified, we set $f_c=28$~GHz, $n_{\rm eff}=1.44$, $\lambda_{\rm g}=\lambda/n_{\rm eff}$, $\eta_0=(\lambda/4\pi)^2$, $H=3$~m, $P_{\rm t}=0$~dBm, and $\sigma^2=-90$~dBm. For the channel model in~\eqref{eq:channel}, the candidate locations are uniformly spaced along the waveguide with $x_n=(n-1)\Delta$. The user is uniformly distributed over $[0,L]\times[-2,2]$~m$^2$, where $L=(N-1)\Delta$.

The average achievable rate and array-gain efficiency are
\begin{equation}
  R=\mathbb E\!\left[\log_2\!\left(1+\frac{P_{\rm t}G}{\sigma^2}\right)\right],
  \quad
  \mathcal E=\mathbb E\!\left[\frac{G}{G_{\rm ideal}}\right],
  \label{eq:simulation_metrics}
\end{equation}
where we evaluate $G/G_{\rm ideal}$ for each channel realization and average the resulting ratios to obtain $\mathcal E$.

\begin{figure}[!t]
\centering
\includegraphics[width=0.96\columnwidth]{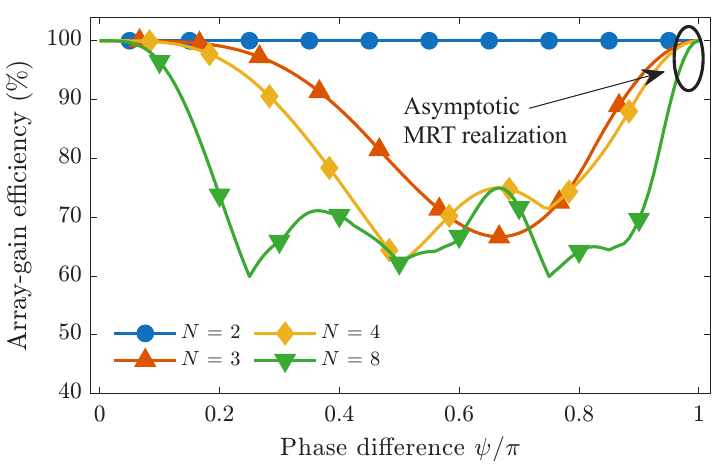}
\caption{Efficiency $G/G_{\rm ideal}$ versus the normalized phase difference $\psi/\pi$.}
\label{fig:mrt_joint}
\end{figure}

For DM-GPA with multiple elements, we perform an adaptive search over $\zeta$ in~\eqref{eq:aggregate_envelope} with a relative tolerance of $10^{-4}$ or smaller. For conventional PASS, we sweep $\varphi$ over $[0,2\pi)$ and evaluate~\eqref{eq:binary_gain} by activating the $k$ PAs with the largest projections $\operatorname{Re}\{g_ne^{-\mathrm{j}\varphi}\}$ for each $k=1,\ldots,N$. We average the Monte Carlo results over 1000 independent realizations.

\subsection{Array Gain With Two Elements}
\label{subsec:numerical_two_element}

We first fix $q_1=1$ and investigate the impact of adjusting $q_2$ on the array gain. As shown in Fig.~\ref{fig:two_element}(a), the analytical results in Lemma~\ref{lem:two_optimal} closely match those obtained by exhaustive search over $\delta$. Interestingly, when the second channel is weaker than the first, the array gain initially increases with the phase difference $\psi$. This is because compensating for the phase difference also reduces the power radiated by the second element. In particular, when $\cos\psi=\eta$, DM-GPA achieves coherent combining with the power allocation required by MRT, in agreement with Remark~\ref{rem:two_mrt}.

For equal channel amplitudes, both DM-GPA and conventional PASS realize MRT when the channel coefficients are in phase. However, the array gain improvement of DM-GPA over PASS is most pronounced when the channel coefficients are in quadrature. In this case, activating the second PA in PASS yields no additional array gain, whereas DM-GPA can still benefit from the second element by partially compensating for the phase difference.

Fig.~\ref{fig:two_element}(b) further illustrates the impact of element spacing for $\eta=1$ and $q_1=1$. For in-phase guided signals, the average efficiency decreases with $\Delta$ up to $\Delta_{\rm c}$, in agreement with Lemma~\ref{lem:spacing}. The minimum efficiency decreases more rapidly since the free-space path difference is largest at the endpoints of $[0,\Delta]$ and remains zero at the midpoint. For $\Delta\geq\Delta_{\rm c}$, there always exist user locations where the channel coefficients are in phase opposition. At these locations, it is optimal to deactivate the second element, as shown in Remark~\ref{rem:two_phase_extremes}. Hence, the minimum efficiency levels off. The average efficiency can increase again since the signals near the endpoints gradually move away from phase opposition.

We next jointly adjust both radiation coefficients using the exact channel amplitudes and the spacings in~\eqref{eq:matched_spacing}. Fig.~\ref{fig:two_element}(c) plots the minimum amplitude scaling factor $\xi$ required for MRT, normalized by $\sqrt{P_{\rm t}/2}$. For $\Delta<\Delta_{\rm c}$, a finite $\xi$ suffices to realize MRT at any user location between the elements. At $\Delta=\Delta_{\rm c}$, the channel coefficients approach phase opposition as the user approaches either endpoint. It follows from Lemma~\ref{lem:two_joint_mrt} that both $|q_1|$ and $|q_2|$ approach zero. Consequently, $\xi$ in~\eqref{eq:amplitude_scaling} increases without bound to maintain the same total radiated power. For larger spacings, the same behavior occurs at interior locations. These results verify Corollary~\ref{cor:two_joint_spacing}.

\begin{figure}[!t]
\centering
\includegraphics[width=0.96\columnwidth]{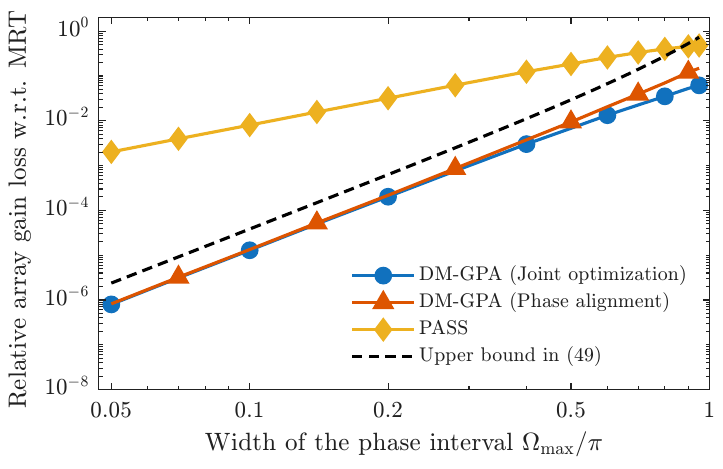}
\caption{Average relative loss $\mathbb E[1-G/G_{\rm ideal}]$ versus $\Omega_{\max}/\pi$ for $N=64$.}
\label{fig:phase_loss}
\end{figure}

\subsection{Array Gain With Multiple Elements}
\label{subsec:numerical_multi_element}
\subsubsection{Conditions for Realizing MRT}
To investigate whether DM-GPA can still realize MRT with more than two elements, we consider $g_n=\exp[-\mathrm{j}(n-1)\psi]$ in Fig.~\ref{fig:mrt_joint}.

For $0<\psi<\pi$, DM-GPA can realize MRT with any two adjacent elements. However, including a third consecutive element introduces an array gain loss w.r.t.~MRT. This is because MRT requires equal power allocation for equal channel amplitudes, whereas~\eqref{eq:lorentzian} allows at most two distinct phases for a given nonzero radiation amplitude. Hence, the three distinct channel phases cannot be compensated for simultaneously with equal power allocation. The efficiency increases again near $\psi=\pi$, where the odd- and even-indexed channel coefficients are close to $1$ and $-1$, respectively. At $\psi=\pi$, DM-GPA can approach the MRT bound arbitrarily closely only as $\xi\to\infty$, in agreement with Theorem~\ref{thm:multi_mrt}.

\begin{figure}[!t]
\centering
\includegraphics[width=0.96\columnwidth]{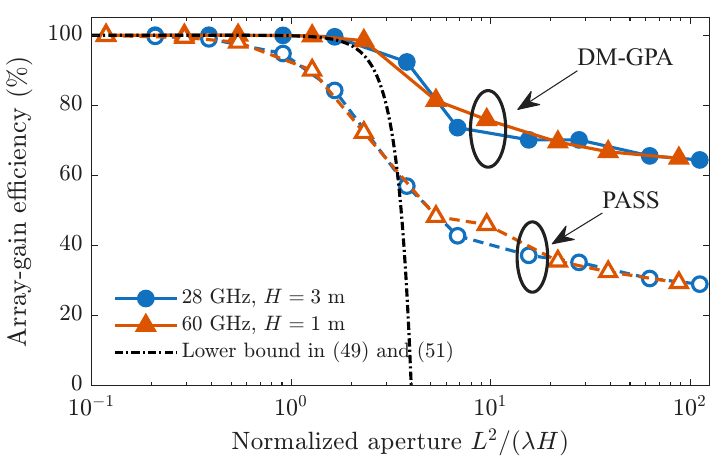}
\caption{Array-gain efficiency $G/G_{\rm ideal}$ versus the normalized aperture $L^2/(\lambda H)$ for $\Delta=\lambda_{\rm g}$ and a user directly below the array center.}
\label{fig:aperture_efficiency}
\end{figure}

\begin{figure}[!t]
\centering
\includegraphics[width=0.96\columnwidth]{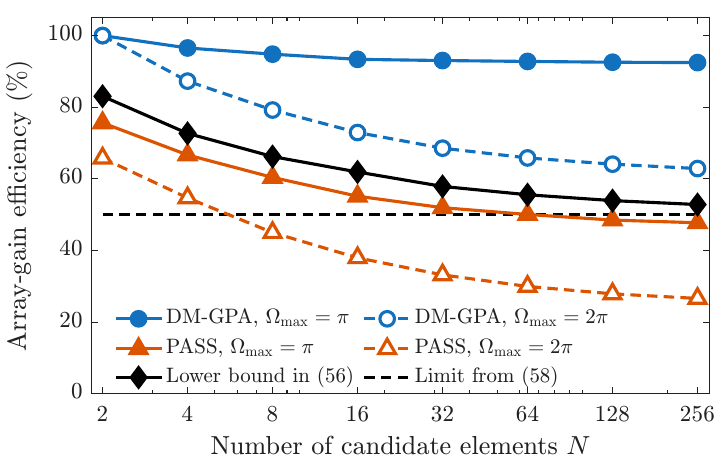}
\caption{Average efficiency $\mathbb E[G/G_{\rm ideal}]$ versus $N$ for random phases.}
\label{fig:gain_scaling_random}
\end{figure}

\subsubsection{Impact of Channel Phase Differences and Array Aperture}
\label{subsec:numerical_phase_span}

Fig.~\ref{fig:phase_loss} compares joint radiation coefficient optimization with phase alignment for equal-amplitude channels, where the phases $\psi_n$ are independently and uniformly distributed over $[-\Omega_{\max}/2,\Omega_{\max}/2]$. Even with phase alignment alone, DM-GPA incurs a much smaller loss w.r.t.~MRT than conventional PASS. In particular, for small $\Omega_{\max}$, setting $\delta_n=\psi_n$ enables coherent combining with nearly equal power allocation. As $\Omega_{\max}$ increases, the radiation amplitudes $\cos\psi_n$ differ more significantly, as discussed in Remark~\ref{rem:multi_phase_spread}. Joint optimization further improves the array gain by allowing small phase differences among the received signals to reduce the power imbalance.

To investigate the impact of free-space propagation, we set $\Delta=\lambda_{\rm g}$ such that the guided signals arrive in phase. In Fig.~\ref{fig:aperture_efficiency}, the curves for different carrier frequencies and waveguide heights nearly coincide when plotted against $L^2/(\lambda H)$, consistent with~\eqref{eq:multi_aperture_phase_span}. The lower bound is evaluated under the equal-amplitude assumption in Lemma~\ref{lem:multi_phase_spread}. For small apertures, both systems approach MRT. Increasing $L$ enlarges the free-space path difference between the center and the edges of the array. DM-GPA can compensate for the resulting phase differences and thus maintain a higher array-gain efficiency than PASS.

\begin{figure}[!t]
\centering
\includegraphics[width=0.96\columnwidth]{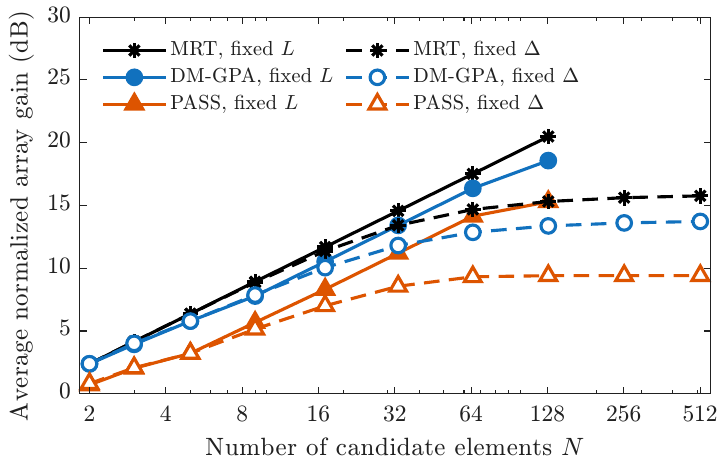}
\caption{Average normalized array gain $10\log_{10}(\mathbb E[G]H^2/\eta_0)$ in dB versus $N$ for fixed $L=64\lambda_{\rm g}$ or fixed $\Delta=16\lambda_{\rm g}$.}
\label{fig:gain_scaling_deployment}
\end{figure}

\begin{figure}[!t]
\centering
\includegraphics[width=0.96\columnwidth]{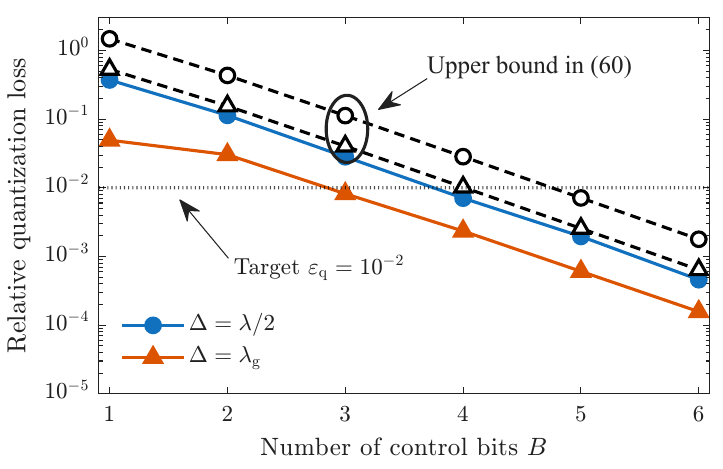}
\caption{Average relative quantization loss $\mathbb E[(G_{\rm D}^{\star}-G_B^{\star})/G_{\rm ideal}]$ versus $B$ for $N=16$.}
\label{fig:resolution}
\end{figure}

\begin{figure*}[!t]
\begin{minipage}[t]{\columnwidth}
\centering
\includegraphics[width=0.96\columnwidth]{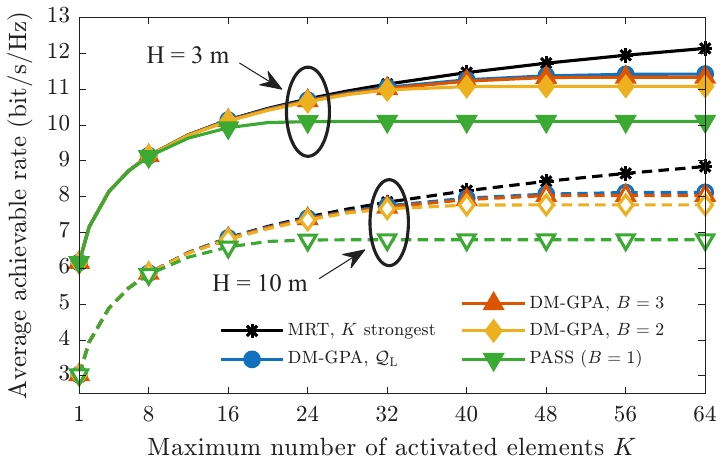}
\caption{Average achievable rate versus the maximum number of activated elements $K$ for $N=64$ and $\Delta=\lambda/2$.}
\label{fig:rate_activation_budget}
\end{minipage}\hfill
\begin{minipage}[t]{\columnwidth}
\centering
\includegraphics[width=0.96\columnwidth]{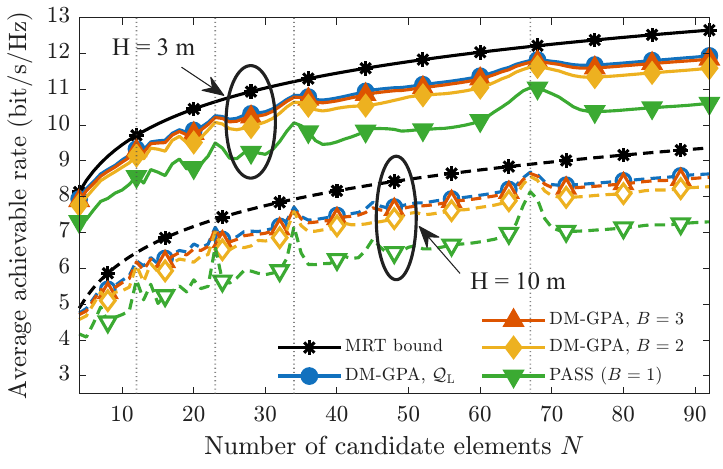}
\caption{Average achievable rate versus $N$ for $L=66\lambda_{\rm g}$. The vertical dotted lines indicate $\Delta=m\lambda_{\rm g}$.}
\label{fig:rate_candidate_density}
\end{minipage}
\end{figure*}

\subsubsection{Array Gain Scaling With the Number of Elements}
\label{subsec:numerical_gain_scaling}

Fig.~\ref{fig:gain_scaling_random} compares the array-gain efficiencies of DM-GPA and conventional PASS for equal-amplitude channels with independent phases $\psi_n$ uniformly distributed over $[0,\Omega_{\max})$. For $\Omega_{\max}=\pi$, the phase adjustment range in~\eqref{eq:lorentzian} allows DM-GPA to coherently combine the signals from all elements at the user, as discussed in Remark~\ref{rem:multi_phase_spread}. For $\Omega_{\max}=2\pi$, such phase alignment is possible only when all channel phases lie within a semicircle, which becomes less likely as $N$ increases. This explains the larger array gain loss w.r.t.~MRT in the latter case. Since $2\psi_n$ modulo $2\pi$ is uniformly distributed over $[0,2\pi)$ in both cases, the average lower bound in~\eqref{eq:multi_general_gain_bound} is the same and approaches $1/2$ as $N$ increases, in agreement with Remark~\ref{rem:multi_gain_scaling}. Even for $\Omega_{\max}=2\pi$, DM-GPA achieves well over half the MRT gain, whereas the efficiency of conventional PASS falls below $1/2$ for large $N$. Despite the decrease in array-gain efficiency, the array gain of DM-GPA still scales linearly with $N$, as established in Lemma~\ref{lem:multi_gain_scaling}.

We further investigate whether this linear scaling still holds when distance-dependent path loss is taken into account. In Fig.~\ref{fig:gain_scaling_deployment}, we consider two deployment scenarios with a fixed array aperture and a fixed element spacing, respectively. The length of the user region is fixed at $64\lambda_{\rm g}$ in both cases. With a fixed aperture, additional elements remain within the service region and the array gain increases approximately linearly with $N$. With a fixed spacing, additional elements are increasingly far from the user. Consequently, even the MRT bound saturates due to path loss, in agreement with Remark~\ref{rem:multi_gain_scaling}.

\subsubsection{Finite Control Resolution}
\label{subsec:numerical_resolution}

In Fig.~\ref{fig:resolution}, we normalize the loss and its upper bound in~\eqref{eq:multi_quantization_loss_bound} by $G_{\rm ideal}$ before averaging over user locations. Fewer bits are required to meet the same average loss target for $\Delta=\lambda_{\rm g}$ than for $\Delta=\lambda/2$, since the guided signals already arrive in phase in the former case. For both spacings, the loss decreases approximately as $4^{-B}$ at high resolutions, in agreement with Remark~\ref{rem:multi_resolution_loss}. The upper bound in~\eqref{eq:multi_quantization_loss_bound} is conservative since it assumes the maximum angular quantization error at each element.

\subsection{Achievable Rate of DM-GPA and Conventional PASS}
\label{subsec:numerical_performance}
We finally investigate how the flexibility in element activation and radiation coefficient adjustment affects the achievable rate.

\subsubsection{Impact of the Activation Budget}
\label{subsec:numerical_rate_budget}

In Fig.~\ref{fig:rate_activation_budget}, we fix the candidate locations and allow at most $K$ elements to be activated. Accordingly, we retain the $K$ largest terms in~\eqref{eq:ideal_bound} and~\eqref{eq:aggregate_envelope} for MRT and DM-GPA, respectively, and restrict the search for PASS to $k\leq K$.

As shown in the figure, the rate improvement of DM-GPA over PASS is marginal for small $K$. This is because PASS can select a few strong channels with similar phases. However, activating an additional PA reduces the power allocated to each of the previously activated PAs. As $K$ increases, the contribution of an additional PA with an unfavorable channel phase may no longer compensate for this power reduction. Consequently, the optimal number of activated PAs in PASS can be smaller than $K$, and the rate saturates. By adjusting the radiation amplitudes and phases, DM-GPA can make effective use of more elements. As a result, its rate advantage becomes more pronounced as $K$ increases.

\subsubsection{Impact of Candidate Density}
\label{subsec:numerical_rate_density}

Fig.~\ref{fig:rate_candidate_density} shows that increasing the number of candidate elements can even reduce the rate of conventional PASS. For a fixed aperture, increasing $N$ changes the spacing $\Delta=L/(N-1)$. Hence, the previously selected PA locations may no longer be available. In particular, the rate of PASS exhibits pronounced peaks at $\Delta=m\lambda_{\rm g}$, where the guided signals arrive in phase. A small deviation from these spacings introduces a phase difference that accumulates along the waveguide, as shown in~\eqref{eq:multi_total_phase_span}.

By adjusting the radiation coefficients at the selected locations, DM-GPA partially compensates for these phase differences and follows the increasing trend of the MRT bound more closely. Moreover, for both waveguide heights in Figs.~\ref{fig:rate_activation_budget} and~\ref{fig:rate_candidate_density}, 3-bit control achieves nearly the same rate as continuous control. Thus, DM-GPA can achieve these rate improvements with only a few control bits per element, without requiring a dedicated APU at each element.

\section{Conclusion}
\label{sec:conclusion}
In this paper, we have characterized when the radiation control provided by DM-GPA is sufficient to realize MRT.
The results show that phase alignment alone does not determine the attainable array gain.
The associated radiation amplitudes must also provide the required power allocation.
Joint coefficient adjustment resolves this conflict for two elements in the generic case.
Some channel pairs admit only a limiting approach to MRT, and this approach requires unbounded feed scaling at fixed radiated power.
With more elements, the geometry of the complex channel coefficients determines whether an irreducible gap remains.
Nevertheless, the continuous-control supremum retains at least half the MRT gain under the adopted normalization.
The aperture and quantization bounds provide a basis for dividing an allowable gain loss between phase variation and finite control resolution in the analyzed deployment.
The numerical results further show that coefficient control reduces sensitivity to candidate spacing and allows more elements to contribute usefully than binary activation.
3-bit control nearly matches continuous control in the simulated deployments.
These findings identify the value of additional radiation control under a common feed, as well as the channel conditions and feed-scaling requirements that limit exact MRT realization.

\appendices
\section{Proof of Lemma~\ref{lem:spacing}}
\label{app:spacing_proof}
We first show that the path difference $d(u,\Delta)$ increases with the element spacing $\Delta$ for any fixed normalized user location $u\neq1/2$. Since $d(u,\Delta)=d(1-u,\Delta)$, it suffices to consider $0\leq u<1/2$. In this case, differentiation of~\eqref{eq:path_difference} w.r.t.~$\Delta$ yields
\begin{align}
  \frac{\partial d(u,\!\Delta)}{\partial\Delta}
  \!=\!\Delta\!\left[\!\frac{(1\!-\!u)^2}{\sqrt{H^2+\Delta^2(1\!-\!u)^2}}
  -\frac{u^2}{\sqrt{H^2\!+\!\Delta^2u^2}}\!\right].
  \label{eq:path_derivative}
\end{align}
For a given $\Delta>0$, define $q(v)=v^2/\sqrt{H^2+\Delta^2v^2}$ on $[0,\infty)$. For $v>0$, we have
\begin{equation}
  q'(v)=\frac{v(2H^2+\Delta^2v^2)}{(H^2+\Delta^2v^2)^{3/2}}>0.
  \label{eq:q_derivative}
\end{equation}
Since $1-u>u$, it follows from~\eqref{eq:path_derivative} and~\eqref{eq:q_derivative} that $\partial d(u,\Delta)/\partial\Delta=\Delta[q(1-u)-q(u)]>0$. At the midpoint, we have $d(1/2,\Delta)=0$ for any $\Delta$.

We next investigate how the path difference affects the array gain. For $0<\psi<\pi$, differentiating~\eqref{eq:phase_gain} w.r.t.~$\psi$ yields
\begin{equation}
  F'(\psi)=\frac{\sin\psi}{2}
  \left(\frac{\cos\psi}{\sqrt{1+\sin^2\psi}}-1\right)<0.
  \label{eq:F_derivative}
\end{equation}
Hence, $F(k_0d(u,\Delta))$ decreases with $d(u,\Delta)$ as long as $k_0d(u,\Delta)\leq\pi$. According to~\eqref{eq:path_difference}, the maximum path difference is attained at $u=0$ and $u=1$. Thus, the above condition holds for all $u\in[0,1]$ if and only if
\begin{equation}
  k_0\big(\sqrt{H^2+\Delta^2}-H\big)\leq\pi,
  \label{eq:phase_region}
\end{equation}
which is equivalent to $\Delta\leq\Delta_{\rm c}$ with $\Delta_{\rm c}$ defined in~\eqref{eq:critical_spacing}.

Consequently, for $0<\Delta\leq\Delta_{\rm c}$, the integrand in~\eqref{eq:normalized_average} strictly decreases with $\Delta$ for all $u\neq1/2$ and remains constant at $u=1/2$. Integrating over $u$ shows that $\overline{G}(\Delta)$ is strictly decreasing over $(0,\Delta_{\rm c}]$. Hence, if $\lambda_{\rm g}\leq\Delta_{\rm c}$, the smallest spacing in~\eqref{eq:matched_spacing}, i.e., $\Delta=\lambda_{\rm g}$, maximizes the average array gain within this interval. This concludes the proof of Lemma~\ref{lem:spacing}.

\section{Proof of Lemma~\ref{lem:multi_phase_spread}}
\label{app:multi_phase_spread_proof}
Set $\delta_n=\psi_n-\psi_0$ and choose the feasible coefficients
\begin{subequations}
\label{eq:multi_phase_construction}
\begin{align}
  q_n&=\cos\delta_n\exp(\mathrm{j}\delta_n),
  \label{eq:multi_phase_coefficients}\\
  g_nq_n&=\rho\cos\delta_n\exp(-\mathrm{j}\psi_0).
  \label{eq:multi_phase_aligned_channels}
\end{align}
\end{subequations}
All received contributions have the same phase. Define $\mu_1=N^{-1}\sum_{n=1}^{N}\cos\delta_n$ and $\mu_2=N^{-1}\sum_{n=1}^{N}\cos^2\delta_n$. Since $G_{\rm ideal}=N\rho^2$, the resulting efficiency is
\begin{equation}
  \frac{G(\mathbf q)}{G_{\rm ideal}}=\frac{\mu_1^2}{\mu_2}.
  \label{eq:multi_phase_constructive_efficiency}
\end{equation}
Let $c_{\min}=\cos(\Omega/2)>0$. Each $\cos\delta_n$ lies in $[c_{\min},1]$, so $(\cos\delta_n-c_{\min})(\cos\delta_n-1)\leq0$ gives $\mu_2\leq(1+c_{\min})\mu_1-c_{\min}$. Moreover, $[(1+c_{\min})\mu_1-c_{\min}]/\mu_1^2\leq(1+c_{\min})^2/(4c_{\min})$. Hence $\mu_1^2/\mu_2\geq4c_{\min}/(1+c_{\min})^2=1-\tan^4(\Omega/4)$. The joint optimum is at least this feasible gain, and~\eqref{eq:ideal_bound} gives the upper bound.
This concludes the proof of Lemma~\ref{lem:multi_phase_spread}.

\bibliographystyle{IEEEtran}
\bibliography{main_references}

\end{document}